\documentclass[journal]{IEEEtran}
\usepackage{amsmath,amsfonts}
\usepackage{algorithmic}
\usepackage{algorithm}
\usepackage{array}
\usepackage[caption=false,font=normalsize,labelfont=sf,textfont=sf]{subfig}
\usepackage{textcomp}
\usepackage{stfloats}
\usepackage{url}
\usepackage{verbatim}
\usepackage{graphicx}
\usepackage{cite}

\usepackage{color}
\usepackage{setspace}
\usepackage{amssymb}
\usepackage{mathrsfs}
\usepackage{bm}
\usepackage{cases}

\usepackage{booktabs}

\usepackage{hyperref}
\hypersetup{
    colorlinks=true,
    linkcolor=black,
    citecolor=black,
    urlcolor=black,
    pdfborder={0 0 0},
}

\newtheorem{asp}{\bf Assumption}
\newtheorem{lem}{\bf Lemma}
\newtheorem{thm}{\bf Theorem}
\newtheorem{rmk}{Remark}

\newtheorem{ctn}{\bf Criterion}

\newcommand{\diag}[1]{\mathrm{diag}\!\left(#1\right)}
\newcommand{\vect}[1]{\mathrm{vec}\!\left(#1\right)}
\newcommand{\vecd}[1]{\mathrm{vecd}\!\left(#1\right)}
\newcommand{\real}[1]{\mathrm{Re}\!\left(#1\right)}
\newcommand{\trace}[1]{\mathrm{Tr}\!\left(#1\right)}

\renewcommand{\IEEEQED}{\IEEEQEDopen}

\begin{document}

\title{Mobile Channel Sensing: Holography-Enabled Channel Prediction for Efficient 6G Communications}

\author{Jindiao Huang, Haifan Yin, ~\IEEEmembership{Senior Member,~IEEE}, Yuhao Zhang, Xin Su, and Guojun Xiao
        
\thanks{This work was supported in part by the Mobile Information Network-National Science and Technology Major Project under Grant 2026ZD1306400, in part by the Major Program (JD) of Hubei Province under Grant 2025BEA001, and in part by the Fundamental Research Funds for the Central Universities. \textit{(Corresponding author: Haifan Yin.)}

Jindiao Huang, Haifan Yin and Yuhao Zhang are with the School of Electronic Information and Communications, Huazhong University of Science and Technology, Wuhan 430074, China (e-mail: jindiaohuang@hust.edu.cn; yin@hust.edu.cn; yhz@hust.edu.cn).

Xin Su and Guojun Xiao are with Datang Mobile Communication Equipment Co. LTD., Beijing 100083, China (e-mail: suxin@cictmobile.com; xiaoguojun@cictmobile.com).
}
}



\maketitle
\begin{abstract}
Holographic principle-enabled communication is envisioned as a revolutionary technology with the potential to transform future wireless communication systems. As a key implementation of this paradigm, the holographic interference surface (HIS) aims to explore holography-driven channel prediction strategies for building energy efficient 6G systems. The self-interference arising from quadratic terms in holograms and the parameter coupling induced by the Doppler effect constitute the two primary challenges in holographic channel prediction. To address the above issues, we propose a mobile channel sensing architecture. By adopting a dual-path quadrature holographic sampling approach, we introduce novel channel prediction strategies that circumvent the limitations of classical holographic signal processing frameworks in mobile scenarios. Applying the compressed sensing theory, we develop two distinct methods termed the linearization-based prediction (LEAP) and quadratic elimination-based prediction (QUEST). Within this architecture, the structure of reference wave matrices serves as a new source of performance gain in holography-driven channel prediction. Therefore, design criteria for reference wave matrices are provided to enhance prediction accuracy, along with several practical matrix configurations. Moreover, the lower bound of the proposed holographic predictor is derived analytically. Simulation results confirm that the proposed framework can achieve accurate prediction.
\end{abstract}


\section{Introduction}
\IEEEPARstart{D}{riven} by the ongoing digital transformation of society and economy, the sixth-generation (6G) communication system is envisioned to form a ubiquitous distributed intelligent network. It aims to establish the foundation for the ``Internet of Everything'' through the deep integration of communication, sensing, and computing capabilities \cite{Chen:23JSAC}. Emerging intelligent integrated communication scenarios, such as extended reality, smart factories, and autonomous driving, are pushing future systems toward Tbps-scale data rates, Kbps/Hz-scale spectral efficiency, and $\mu$s-level latency \cite{You:23WC}.

Exploring new degrees of freedom (DoF) to enhance system performance has been a proven pathway for system evolution, as illustrated by the successful deployment of massive multiple-input multiple-output (MIMO) in current wireless systems \cite{Lu:14JSTSP}. Guided by this principle, architectures such as distributed MIMO and extremely large-scale MIMO (XL-MIMO) \cite{Lu:22TWC} have emerged. These solutions employ massive antenna arrays to fully exploit spatial DoF in line with 6G requirements. However, under conventional system architectures, each antenna with independent tuning capability requires a dedicated radio frequency (RF) chain. This inevitably leads to a substantial increase in overall system power consumption, thereby impeding practical deployment and contradicting the green communication vision for 6G \cite{Marco:20JSAC}.

\subsection{Literature Review}
To address these challenges, holographic principle-enabled communication system has emerged as a promising solution \cite{Shao:25NC, Gong:24CST}. Holography, a wavefield sensing and manipulation technology based on intensity information, holds significant potential for cost-effective wavefield adjustment. This capability inherently offers two key advantages for holographic radio in meeting 6G requirements \cite{Huang:20WC}. On the one hand, the intrinsic nature of holographic technology in electromagnetic (EM)-level signal processing enhances its sensitivity to variations in the EM environment. This innate sensing capability naturally aligns with integrated sensing and communications. On the other hand, its processing mode, which primarily relies on intensity information, offers the potential to reduce dependency on large numbers of RF chains.

From the perspective of EM information theory (EIT), the authors of \cite{Xu:26TWC} derived a 3D line-of-sight channel capacity formula and constructed a novel channel model, aiming to explore design and optimization principles for holographic communication based on the physical properties of EIT. A holographic MIMO (HMIMO)-assisted user-centric cell-free integrated terrestrial and non-terrestrial network is proposed in \cite{Li:25Network} to overcome the limitations of conventional networks in terms of coverage, reliability, and resource-utilization efficiency. By introducing Lorentz-constrained holography, dynamic metasurface antennas can reduce the required number of RF chains and simplify analog circuitry, while the authors of \cite{Al:26TWC} addressed resource allocation in multi-user networks to achieve a balance between reduced system complexity and beamforming performance. Holographic communication systems also demonstrate notable versatility. In \cite{Zhu:25TCOM}, the authors proposed a reconfigurable holographic surface (RHS)-based integrated sensing and communication system to maximize the sensing mutual information. Meanwhile, the integration of RHS and fluid antenna systems is achieved in \cite{Zhang:25JSAC} by constructing a 384-element prototype.

\subsection{Motivation and Contribution}
Current research on holographic communications primarily focuses on exploring its potential to enhance communication performance, with studies demonstrating that holographic radio can effectively empower diverse intelligent communication scenarios. However, the potential of holographic communication to reduce energy consumption and system complexity remains significantly underexplored, despite being a unique capability that distinguishes it from other technological paradigms. We contend that holographic principle-enabled communication system offers a promising approach for optimizing energy efficiency (EE) at the physical layer. By transcending the performance limitations inherent in resource scheduling-based energy reduction strategies, this approach provides a novel solution for the deployment of XL-MIMO.

In our prior work \cite{Huang:24TWC,Huang:26TWC}, we conducted preliminary investigations into this issue, establishing channel estimation strategies and corresponding hardware architectures, termed holographic interference surfaces (HISs), within the classical holographic signal processing framework. This framework initiates by linearizing time-domain signals to compensate for the nonlinear characteristics of holograms, followed by parameter estimation of the linear structure. Nevertheless, Doppler effects inherently couple linearization and parameter estimation, making it unsuitable for high-mobility scenarios.

To address the aforementioned challenges, we first propose an improved hardware architecture in which each unit is equipped with dual-path hologram sampling capability. This design translates the conventional time-domain linearization process into the spatial domain, thereby eliminating the coupling issues inherent in signal processing. Furthermore, the expanded spatial-domain sampling enhances the flexibility of holographic signal processing, allowing the system to operate beyond the constraints of the classical holographic processing framework. To meet the increased sampling demands introduced by the hardware design, we adopt compressed sensing theory for channel prediction. Building on the principles of linearization and quadratic elimination, we develop two distinct channel prediction strategies. These strategies demonstrate that holography-enabled communication systems can achieve highly efficient and accurate channel prediction while maintaining simplified hardware designs.
The main contributions of our paper are summarized as follows:
\begin{itemize}
    \item{A mobile channel sensing architecture is proposed for channel prediction in holographic communication systems. By employing dual-path holographic sampling, the proposed architecture overcomes the limitations of classical holographic signal processing in mobile scenarios, thereby extending new dimensions for performance enhancement in holographic channel prediction.}
    \item{Two distinct compressed sensing-based holographic channel prediction methods are proposed. The linearization-based method offers extremely low computational complexity and superior adaptability in low SNR scenarios. The quadratic elimination-based method further exploits spatial DoF and achieves enhanced performance in high SNR conditions.}
    \item{The space-time structure of the reference wave matrix is demonstrated to be a new dimension for enhancing the performance of holographic channel prediction. We develop design criteria for reference wave matrices and propose multiple feasible configurations. Numerical results demonstrate that optimizing the reference wave matrix can effectively improve the accuracy of holographic channel prediction.}
\end{itemize}

\subsection{Organization and Notation}
\textit{Organization:} The remainder of this paper is organized as follows. Sec. \ref{sec_Mdl} introduces the uniform planar array (UPA) channel model and the system model for holographic channel prediction. Sec. \ref{sec_HCP} presents two holographic channel prediction methods developed from different perspectives to suppress self-interference effects in holograms. In Sec. \ref{sec_DesMtx}, we analyze the mutual coherence of the measurement matrix and propose several reference wave matrix structures under the quadrature criterion. Sec. \ref{sec_PrfAnl} derives the theoretical lower bound on the performance of the proposed holographic channel prediction method. Sec. \ref{sec_NumRes} provides simulation results, and the final conclusions are presented in Sec. \ref{sec_Concl}.

\textit{Notation:} Boldface letters denote matrices and vectors, and $\triangleq$ denotes definition. $\mathbf{I}_N$ is the $N \times N$ identity matrix. For matrix $\mathbf{X}$, $\mathbf{X}^{-1}$, $\mathbf{X}^\dagger$, $\mathbf{X}^{*}$, $\mathbf{X}^{T}$, and $\mathbf{X}^{H}$ denote its inverse, Moore--Penrose pseudoinverse, conjugate, transpose, and conjugate transpose, respectively; $[\mathbf{X}]_{i,:}$, $[\mathbf{X}]_{:,j}$, and $[\mathbf{X}]_{i,j}$ denote its $i$-th row, $j$-th column, and $(i,j)$-th entry. For vector $\mathbf{x}$, $[\mathbf{x}]_n$ is its $n$-th entry. $\vect{\mathbf{X}}$ and $\vecd{\mathbf{X}}$ denote the vectorization and diagonal-entry vector of $\mathbf{X}$, and $\diag{\mathbf{x}}$ is the diagonal matrix formed from $\mathbf{x}$. For matrices $\mathbf{X}$ and $\mathbf{Y}$, $\mathbf{X} \otimes \mathbf{Y}$, $\mathbf{X} \odot \mathbf{Y}$, $\mathbf{X}\circ\mathbf{Y}$, and $\mathbf{X}\oslash\mathbf{Y}$ denote the Kronecker, Khatri--Rao, Hadamard, and Hadamard-division products, respectively. Moreover, $|\mathbf{X}|^2=\mathbf{X}\circ\mathbf{X}^*$, and $\sqrt{\mathbf{X}}$ denotes the Hadamard root.

\section{Channel and System Model} \label{sec_Mdl}
In this section, we first introduce the 3GPP clustered delay line (CDL) channel model and then present the system model based on the principle of holographic interference. Furthermore, we analyze two primary challenges in holographic channel prediction, considering both the structure of holographic signals and the underlying processing logic.

\subsection{Channel Model} \label{sec_Mdl_Chnl}
We consider a mobile scenario, where the base station (BS) is equipped with the HIS composed of $N_v$ rows and $N_h$ columns of radiation units. The horizontal and vertical unit spacing are denoted by $D_h$ and $D_v$. The number of the HIS units is $N_t = N_v N_h$, and the number of antennas at the user equipment (UE) is 1. The channel contains multiple clusters with each consisting of several scattering rays, constituting a total of $P$ multipaths.

Denote the channel between the HIS and a certain UE at time $t$ by $\bm{\hbar}(t)$, which is expressed as \cite{3GPP:TR38901}
\begin{align}
    \bm{\hbar}(t) 
        \!=\!\! \sum_{p=1}^P \!\beta_p e^{-j2\pi f \tau_p} e^{j \frac{2\pi \hat{\mathbf{r}}_{rx,p}^T \overline{\mathbf{d}}_{rx}}{\lambda_0}} \! e^{j 2\pi \omega_p t} \mathbf{a}(\varphi_p, \vartheta_p), \label{eq_hbar}
\end{align}
where $\beta_p$ and $\tau_p$ denote the complex amplitude and the delay of the $p$-th path respectively. The wavelength $\lambda_0$ is given by the central carrier frequency $f_c$ and the speed of light $c$ as $\lambda_0 = c/f_c$. Additionally, the spherical unit vector of the $p$-th path $\hat{\mathbf{r}}_{rx,p}$ is defined as
\begin{align}
    \hat{\mathbf{r}}_{rx,p} = 
        \begin{bmatrix}
            \sin{\theta_{p,\text{ZOA}}} \cos{\phi_{p,\text{AOA}}} \\
            \sin{\theta_{p,\text{ZOA}}} \sin{\phi_{p,\text{AOA}}} \\
            \cos{\theta_{p,\text{ZOA}}}
        \end{bmatrix},
\end{align}
where $\theta_{p,\text{ZOA}}$ and $\phi_{p,\text{AOA}}$ represent the zenith angle of arrival (ZOA) and azimuth angle of arrival (AOA), respectively. Furthermore, $\overline{\mathbf{d}}_{rx}$ is the location vector of the UE. The Doppler of the $p$-th path is defined as $\omega_p = \hat{\mathbf{r}}_{rx,p}^T \mathbf{v}/\lambda_0$ with the velocity vector of the UE:
\begin{align}
    \mathbf{v} = v 
        \begin{bmatrix}
            \sin{\theta_v} \cos{\phi_v} & \sin{\theta_v} \sin{\phi_v} & \cos{\theta_v}
        \end{bmatrix}^T,
\end{align}
where the speed, velocity zenith angle and velocity azimuth angle are denoted by $v$, $\theta_v$ and $\phi_v$, respectively. The last term in Eq. (\ref{eq_hbar}) is the 3-D steering vector of the $p$-th path, given by
\begin{align}
    \mathbf{a}(\varphi_p, \vartheta_p) = \mathbf{a}_h(\varphi_p) \otimes \mathbf{a}_v(\vartheta_p) \in \mathbb{C}^{N_t},
\end{align}
where
\begin{align}
    \mathbf{a}_h(\varphi_p)
        =&  \begin{bmatrix}
                1 & e^{j 2\pi \frac{D_h \varphi_p}{\lambda_0}} & \cdots & e^{j 2\pi \frac{(N_h - 1) D_h \varphi_p}{\lambda_0}}
            \end{bmatrix}^T, \\
    \mathbf{a}_v(\vartheta_p)
        =&  \begin{bmatrix}
                1 & e^{j 2\pi \frac{D_v \vartheta_p}{\lambda_0}} & \cdots & e^{j 2\pi \frac{(N_v - 1) D_v \vartheta_p}{\lambda_0}}
            \end{bmatrix}^T.
\end{align}
The parameters $\varphi_p$ and $\vartheta_p$ are defined as $\varphi_p \triangleq \sin{\theta_p} \sin{\phi _p}$ and $\vartheta_p \triangleq \cos{\theta_p}$, respectively.

The channel vector $\bm{\hbar}(t)$ has the following equivalent form:
\begin{align}
    \bm{\hbar}(t)
        = \mathbf{A} \mathbf{B} \mathbf{w}(t)^T, \label{eq_hbar_vec}
\end{align} 
where the 3-D steering matrix $\mathbf{A} \in \mathbb{C}^{N_t \times P}$ is given by
\begin{align}
    \mathbf{A}
        = \mathbf{A}_h \odot \mathbf{A}_v
        =   \begin{bmatrix}
                \mathbf{a}(\varphi_1, \vartheta_1) & \cdots & \mathbf{a}(\varphi_P, \vartheta_P)
            \end{bmatrix}, \label{eqA}
\end{align}
with $\mathbf{A}_h \!=\! [\mathbf{a}_h(\!\varphi_1\!), \!\cdots\!, \mathbf{a}_h(\!\varphi_P\!)]$ and $\mathbf{A}_v \!=\! [\mathbf{a}_v(\!\vartheta_1\!), \cdots, \mathbf{a}_v(\!\vartheta_P\!)]$. Given $b_p = \beta_p e^{-j2\pi f \tau_p} \exp ({j \frac{2\pi \hat{\mathbf{r}}_{rx,p}^T \overline{\mathbf{d}}_{rx}}{\lambda_0}})$, the diagonal matrix $\mathbf{B} \in \mathbb{C}^{P \times P}$, containing the delay of all paths, is expressed as
\begin{align}
    \mathbf{B}
        = \diag{ \begin{bmatrix}b_1 & b_2 & \cdots & b_P\end{bmatrix}^T }.
\end{align}
The Doppler vector $\mathbf{w}(t) \in \mathbb{C}^{1 \times P}$ is defined as
\begin{align}
    \mathbf{w}(t)
		=&  \begin{bmatrix}
				e^{j 2\pi\omega_1 t} & e^{j 2\pi\omega_2 t} & \cdots & e^{j 2\pi\omega_P t}
			\end{bmatrix}.
\end{align}

Assume that $L$ equally spaced observations $\bm{\hbar}(t_l)$ are obtained over a period $T$ with instants $t_l = \frac{l}{L} T$. Define a time set $\mathcal{L} \triangleq \{ t_1, t_2, \cdots, t_L \}$ and the channel matrix composed of the L observations in the set $\mathcal{L}$ is given by
\begin{align}
    \bm{\mathcal{H}}(\mathcal{L})
		=& 	\begin{bmatrix}
				\bm{\hbar}(t_1) & \cdots & \bm{\hbar}(t_L)
			\end{bmatrix} \nonumber \\
		=& \mathbf{A} \mathbf{B} \mathbf{W}(\mathcal{L})^T \in \mathbb{C}^{N_t \times L}, \label{eqH}
\end{align}
where the Doppler matrix $\mathbf{W}(\mathcal{L}) \in \mathbb{C}^{L \times P}$ is defined as
\begin{align}
    \mathbf{W}(\mathcal{L})
		= 	\begin{bmatrix}
				\mathbf{w}(t_1)^T & \mathbf{w}(t_2)^T & \cdots & \mathbf{w}(t_L)^T
			\end{bmatrix}^T.
\end{align}
The vectorized form of Eq. (\ref{eqH}) is given by
\begin{align}
    \vect{\bm{\mathcal{H}}(\mathcal{L})}
        =& (\mathbf{W}(\mathcal{L}) \otimes \mathbf{A}) \cdot \vect{\mathbf{B}} \\
        =& (\mathbf{W}(\mathcal{L}) \odot \mathbf{A}) \cdot \vecd{\mathbf{B}}. \label{eq_vecdH}
\end{align}
For ease of notation, we define $\bm{\Psi}(\mathcal{L}) \triangleq \mathbf{W}(\mathcal{L}) \otimes \mathbf{A}$, $\bm{\Psi}_o(\mathcal{L}) \triangleq \mathbf{W}(\mathcal{L}) \odot \mathbf{A}$, $\mathbf{b} \triangleq \vect{\mathbf{B}}$, and $\mathbf{b}_o \triangleq \vecd{\mathbf{B}}$.

\begin{figure}[!t]
    \centering
    \includegraphics[width=.8\columnwidth]{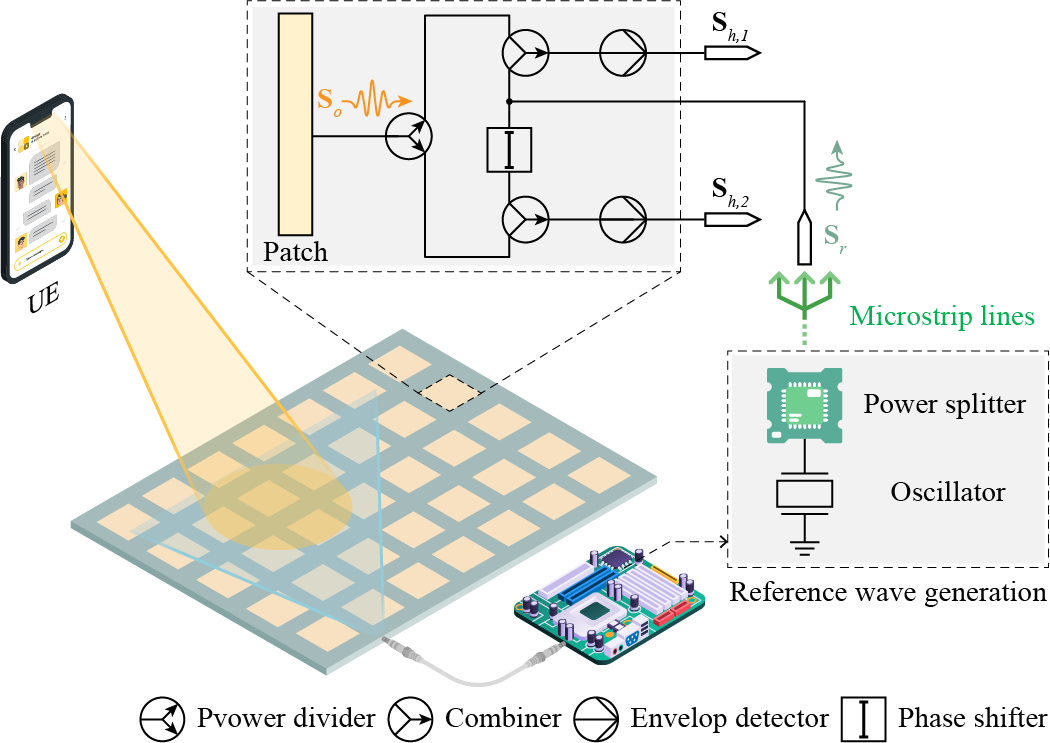}
    \caption{Hardware structure of the mobile channel sensing architecture.}
    \label{fig_SysStruct}
\end{figure}

\subsection{System Model} \label{sec_Mdl_Sys}
The holographic system developed in this study extends the theory of optical holography. To provide a more comprehensive understanding of the operational principles underlying the proposed framework, we begin by presenting a brief overview of the signal processing workflow in optical holography.

In optics, the light wave reflected from an object and incident on the optical sensor, which requires recording, is termed the object wave. To capture the phase variations of the propagating object wave, a known coherent beam, called the reference wave, is introduced during recording. Optical holography estimates the amplitude and phase variations of the object wave by acquiring the interference pattern generated by the superposition of the object and reference waves, thereby enabling the reconstruction of 3D optical field information.

Inspired by this signal processing paradigm, we construct a channel prediction architecture that requires only power acquisition. To facilitate explanation, we adopt certain terminology from optical holography to describe our system. The physical UE-transmitted signal is characterized by
\begin{align}
    \mathbf{y}_o(t)
        =& \sqrt{2}\real{\mathbf{s}_o(t) e^{j2\pi f t}},
\end{align}
where the coefficient $\sqrt{2}$ ensures the power is equal, i.e., $\| \mathbf{y}_o(t) \|_2^2 = \| \mathbf{s}_o(t) \|_2^2$. The baseband equivalent signal $\mathbf{s}_o(t)$ is given by $\mathbf{s}_o(t) = \bm{\hbar}(t) x_t + \mathbf{n}(t)$, where $x_t$ is the transmitted pilot symbol and $\mathbf{n}(t) \sim \mathcal{CN}(\mathbf{0},\sigma^2 \mathbf{I}_{N_t})$ is zero-mean complex Gaussian noise. Throughout the paper, we consider identical pilot symbols so that $x_t = 1$.

The sinusoidal signal generated by the HIS is termed the reference wave. In the system depicted in Fig. \ref{fig_SysStruct}, the HIS generates the reference wave signal through a local oscillator (LO) operating at the same frequency as the object wave. This signal is then distributed to each unit via a power splitter and microstrip lines. To compensate for the Doppler effect, each unit of the HIS is designed to simultaneously acquire two independent hologram sequences, thereby requiring two distinct reference waves. The $m$-th reference wave under the proposed hardware architecture is expressed as
\begin{align}
    \mathbf{y}_{r,m}(t)
        =& \sqrt{2}\real{\mathbf{s}_{r,m}(t) e^{j2\pi f t}},
\end{align}
where $\mathbf{s}_{r,m}(t)$ denotes the amplitude and phase distribution at time $t$. At each unit, the object wave and the reference wave are combined in a signal combiner. The power of the resultant signal is subsequently detected by an envelope detector (ED). The acquired power information, referred to as the hologram, is then used for channel prediction. Therefore, the $m$-th hologram vector is characterized by
\begin{align}
    \mathbf{s}_{h,m}(t)
		=& | \mathbf{s}_{r,m}(t) + \mathbf{s}_o(t) |^2 \nonumber \\
		=& 2\real{\mathbf{s}_{r,m}^*(t) \circ \mathbf{s}_o(t)} + |\mathbf{s}_{r,m}(t)|^2 + |\mathbf{s}_o(t)|^2. \label{eq_sh}
\end{align}

As Doppler shift manifests in the time-domain variation of the channel, additional time-domain sampling of the hologram is required to accurately predict the CSI. Accordingly, we define the reference wave and object wave over time set $\mathcal{L}$ as follows:
\begin{align}
    \mathbf{S}_{r,m}(\mathcal{L})
        \triangleq& \begin{bmatrix}
            \mathbf{s}_{r,m}(t_1) & \cdots & \mathbf{s}_{r,m}(t_L)
        \end{bmatrix}, \\
    \mathbf{S}_o(\mathcal{L})
        \triangleq& \begin{bmatrix}
            \mathbf{s}_o(t_1) & \cdots & \mathbf{s}_o(t_L)
        \end{bmatrix}
        = \bm{\mathcal{H}}(\mathcal{L}) + \mathbf{N}. \label{eqSo}
\end{align}
In matrix form, holographic interference takes a structure similar to Eq. (\ref{eq_sh}):
\begin{align}
    \mathbf{S}_{h,m}\!(\!\mathcal{L}\!) \!
		\triangleq& \!
            \begin{bmatrix}
                \mathbf{s}_{h,m}(t_1) & \cdots & \mathbf{s}_{h,m}(t_L)
            \end{bmatrix} \nonumber \\
		=& \!2\real{\!\mathbf{S}_{r,m}^*(\!\mathcal{L}\!) \circ \mathbf{S}_o(\!\mathcal{L}\!)\!} \!+\! |\mathbf{S}_{r,m}(\!\mathcal{L}\!)|^2 \!+\! |\mathbf{S}_o(\!\mathcal{L}\!)|^2\!. \label{eq_Sh}
\end{align}

Holographic channel prediction faces two primary challenges. Conventionally, holographic signal processing starts by recovering the original signal from multiple time-domain hologram samples, followed by subsequent processing based on the recovered signal. However, the Doppler effect tightly couples signal recovery with subsequent processing, significantly increasing the computational complexity. To decouple these stages, our strategy shifts signal recovery to the spatial domain, a concept that constitutes the core foundation of our hardware design. Moreover, by increasing spatial rather than temporal sampling, this approach enhances the flexibility of holographic signal processing and enables it to transcend traditional signal recovery paradigms, as elaborated in Sec. \ref{sec_HCP}.

The other critical challenge arises from the nonlinear structure of the hologram, characterized by the presence of multiple quadratic terms involving $\bm{\hbar}(t)$. As will be demonstrated in Sec. \ref{sec_NumRes}, these quadratic terms introduce significant self-interference, substantially degrading channel prediction performance in high SNR regimes. Therefore, eliminating the influence of quadratic terms constitutes a critical design principle for holographic channel prediction algorithms.

\section{Holographic Channel Prediction} \label{sec_HCP}
In this section, we first derive the quantized representation of the CDL channel model for compressed sensing-based channel prediction. Subsequently, two distinct holographic channel prediction strategies are proposed based on different principles for suppressing self-interference effects. The first approach follows the classical holographic processing philosophy. It transforms holograms into linear functions of $\bm{\hbar}(t)$ through element-wise operations across spatial resources, and subsequently employs compressed sensing methods for effective channel prediction. The second approach pre-eliminates quadratic terms by predicting power variations, thereby enhancing prediction accuracy in high SNR scenarios.

\subsection{Quantized Representation of the Channel} \label{sec_HCP_Qnt}
In parameter estimation problems based on compressed sensing, the sensing matrix is typically known, facilitating the recovery of the desired sparse vector \cite{Lee:16TCOM}. The sparsity of the wireless channel originates from the concentrated distribution of scatterers, which is reflected in the delay matrix $\mathbf{B}$ of Eq. (\ref{eq_hbar_vec}). In compressed sensing-enabled CDL channel prediction, the sensing matrix is generally composed of AOAs, ZOAs, and Doppler frequencies. However, these parameters are usually unknown to the transceivers in practice. Therefore, it is necessary to quantize these parameters to construct virtual grids for compressed sensing. To represent the Doppler correctly, its quantization range must be specified. According to the channel model in Sec. \ref{sec_Mdl_Chnl}, given the maximum UE speed $v_{\max}$, the maximum Doppler frequency is $\omega_{\max} = v_{\max} / \lambda_0$. Therefore, the Doppler frequency is quantized over the range $[-\omega_{\max}, \omega_{\max})$.
Given that $\varphi_p$, $\vartheta_p$, and $\omega_p / \omega_{\max}$ all lie within the interval $[-1, 1)$, we perform uniform quantization over this range to generate $G$ grids, expressed as
\begin{align}
    \tilde{\Phi}
        =& \left\{\tilde{\varphi}_g = \frac{2g-1}{G} - 1 \middle| 1 \leq g \leq G \right\}, \\
    \tilde{\Theta}
        =& \left\{\tilde{\vartheta}_g = \frac{2g-1}{G} - 1 \middle| 1 \leq g \leq G \right\}, \\
    \tilde{\Omega}
        =& \left\{ \frac{\tilde{\omega}_g}{\omega_{\max}} = \frac{2g-1}{G} - 1 \middle| 1 \leq g \leq G \right\}.
\end{align}
Thus, the quantized array response matrices and Doppler vector are defined as
\begin{align}
    \tilde{\mathbf{A}}_h
        =& \begin{bmatrix} \mathbf{a}_h(\tilde{\varphi}_1) & \mathbf{a}_h(\tilde{\varphi}_2) & \cdots & \mathbf{a}_h(\tilde{\varphi}_G) \end{bmatrix}, \\
    \tilde{\mathbf{A}}_v
        =& \begin{bmatrix} \mathbf{a}_v(\tilde{\vartheta}_1) & \mathbf{a}_v(\tilde{\vartheta}_2) & \cdots & \mathbf{a}_v(\tilde{\vartheta}_G) \end{bmatrix}, \\
    \tilde{\mathbf{w}}(t)
        =& \begin{bmatrix} e^{j 2\pi\tilde{\omega}_1 t} & e^{j 2\pi\tilde{\omega}_2 t} & \cdots & e^{j 2\pi\tilde{\omega}_G t} \end{bmatrix}.
\end{align}
Different from Eq. (\ref{eqA}), the quantized 3D steering matrix is defined as $\tilde{\mathbf{A}} = \tilde{\mathbf{A}}_h \otimes \tilde{\mathbf{A}}_v$. This definition is motivated by the fact that the quantization matrix generated via the Khatri–Rao product exhibits angular coverage gaps, which hinder the accurate recovery of sparse vectors.

Adopting a non-uniform grid design is a strategy better suited to the characteristics of CDL channels. The work of \cite{Butsenko:18TSP} provides an effective implementation, in which a sparse grid is first used to determine the active region of the parameters, and a refined grid is then constructed within that region to improve estimation accuracy. As changes to the grid construction mainly affect OMP performance without materially altering the holographic signal processing, this step is considered an optional refinement.

Using the above quantized matrices, the channel in Eq. (\ref{eq_hbar_vec}) is represented as
\begin{align}
    \bm{\mathcal{H}}(\mathcal{L})
        = \tilde{\mathbf{A}} \tilde{\mathbf{B}} \tilde{\mathbf{W}}^T(\mathcal{L}) + \mathbf{E}_q
        = \tilde{\bm{\mathcal{H}}}(\mathcal{L}) + \mathbf{E}_q, \label{eqHqnt}
\end{align}
where $\tilde{\mathbf{W}}(\mathcal{L}) = [\tilde{\mathbf{w}}(t_1)^T, \cdots, \tilde{\mathbf{w}}(t_L)^T]^T$ denotes the quantized Doppler matrix and $\mathbf{E}_q$ denotes the quantization error.

\subsection{Linearization-based Prediction} \label{sec_HCP_LEAP}
Since holograms are nonlinear functions of $\bm{\hbar}(t)$, most powerful linear signal analysis tools cannot be directly applied in holographic communications. However, holograms represent the relative distance between object and reference waves in the complex plane, offering a methodology to invert holograms to $\bm{\hbar}(t)$. This inverse mapping transforms the signal recovery problem into an equivalent localization problem in the complex plane, establishing a mapping from nonlinear to linear structures through geometric solutions. Leveraging the reversible nature of holographic nonlinear structures, we develop a prediction strategy that combines linearization with compressed sensing to achieve efficient channel prediction, named linearization-based prediction with orthogonal matching pursuit (LEAP-OMP).

In our previous work \cite{Huang:26TWC}, we proposed a method for recovering the phase of the object wave from multiple holograms, termed geometric rotation-based object wave sensing (GROWS). Leveraging the capability of the HIS to simultaneously capture two independent holograms on the same unit, the object wave can be recovered via GROWS as follows:
\begin{align}
    \hat{\mathbf{S}}_o(\mathcal{L})
        \! =\! \left\{\!\! (1 \!-\! e^{j\mathbf{D}}) \!\circ\! (\mathbf{Z}_1 \!+\! j\sqrt{\mathbf{Z}_2}) \!-\! \frac{1 \!+\! e^{j\mathbf{D}}}{2} \!\!\right\} \!\circ\! \mathbf{S}_{r,1}(\mathcal{L}),
\end{align}
where
\begin{align}
    \mathbf{D}
        =& \arg(\mathbf{S}_{r,1}(\mathcal{L})) - \arg(\mathbf{S}_{r,2}(\mathcal{L})), \\
    \bm{\mathcal{D}}
        =& 8|\sin{(\mathbf{D}/2)}\circ\mathbf{S}_{r,1}(\mathcal{L})|^2, \\
    \mathbf{Z}_1
        =& (\mathbf{S}_{h,1}(\mathcal{L}) - \mathbf{S}_{h,2}(\mathcal{L})) \oslash \bm{\mathcal{D}}, \\
    \mathbf{Z}_2
        =& (\mathbf{S}_{h,1}(\mathcal{L}) + \mathbf{S}_{h,2}(\mathcal{L})) \oslash \bm{\mathcal{D}} - \mathbf{Z}_1 \circ \mathbf{Z}_1 - 1/4.
\end{align}
Based on the quantized channel, the recovered object wave has the following representation
\begin{align}
    \hat{\mathbf{S}}_o(\mathcal{L})
        =& \mathbf{S}_o(\mathcal{L}) + \mathbf{E}_r\nonumber \\
        =& \tilde{\bm{\mathcal{H}}}(\mathcal{L}) + \mathbf{N} + \mathbf{E}_q + \mathbf{E}_r, \label{eqSoHat}
\end{align}
where $\mathbf{E}_r$ is the recovery error. Vectorizing Eq. (\ref{eqSoHat}) yields
\begin{align}
    \vect{\hat{\mathbf{S}}_o(\mathcal{L})}
        =& (\tilde{\mathbf{W}}(\mathcal{L}) \otimes \tilde{\mathbf{A}}) \tilde{\mathbf{b}} + \mathbf{n} + \mathbf{e}_q + \mathbf{e}_r \nonumber \\
        =& \tilde{\bm{\Psi}}(\mathcal{L})  \tilde{\mathbf{b}} + \mathbf{n} + \mathbf{e}_q + \mathbf{e}_r
        \triangleq \hat{\mathbf{s}}_o(\mathcal{L}),
\end{align}
where $\tilde{\bm{\Psi}}(\mathcal{L}) \triangleq \tilde{\mathbf{W}}(\mathcal{L}) \otimes \tilde{\mathbf{A}}$ represents the measurement matrix and $\tilde{\mathbf{b}} \triangleq \text{vec}( \tilde{\mathbf{B}} )$. Then, the estimation of the delay vector is characterized by the following sparse signal recovery problem
\begin{align}
    \hat{\mathbf{b}}_{\text{LP}}
        =& \underset{\tilde{\mathbf{b}}}{\arg\min} \quad \| \tilde{\mathbf{b}} \|_0, \nonumber \\
         & \mathrm{s.t.} \quad \frac{\| \hat{\mathbf{s}}_o(\mathcal{L}) -  \tilde{\bm{\Psi}}(\mathcal{L})  \tilde{\mathbf{b}} \|_2}{\| \hat{\mathbf{s}}_o(\mathcal{L}) \|_2} \leq  \xi,       
\end{align}
where $\xi$ is a parameter to guarantee the estimation accuracy under noise and quantization error. Finally, the predicted CSI is given by
\begin{align}
    \hat{\bm{\hbar}}(t)
        = (\tilde{\mathbf{w}}(t) \otimes \tilde{\mathbf{A}}) \hat{\mathbf{b}}_{\text{LP}}.
\end{align}
In this paper, the sparse signal recovery problem is addressed using the OMP algorithm \cite{Li:18TWC, Xiao:24TWC}. The details of the LEAP-OMP method are summarized in Algorithm \ref{alg_LEAP_OMP}.

\begin{algorithm}[!t]
\setstretch{1.35}
\caption{Linearization-based Prediction with OMP (LEAP-OMP)}
\label{alg_LEAP_OMP}
\begin{algorithmic}[1]
\REQUIRE Hologram vectors $\mathbf{s}_{h,m}(t)$, reference wave vectors $\mathbf{s}_{r,m}(t)$, $t\in\mathcal{L}$.
\ENSURE Prediction of CSI $\hat{\bm{\hbar}}(t)$.
\STATE $\hat{\mathbf{S}}_o(\mathcal{L})
        \!\gets\! \left\{\!\! (1 \!-\! e^{j\mathbf{D}}) \!\circ\! (\mathbf{Z}_1 \!+\! j\sqrt{\mathbf{Z}_2}) \!-\! \frac{1 \!+\! e^{j\mathbf{D}}}{2} \!\!\right\} \!\circ\! \mathbf{S}_{r,1}(\mathcal{L})$.
\STATE $\hat{\mathbf{s}}_o(\mathcal{L})\gets\vect{\hat{\mathbf{S}}_o(\mathcal{L})}$.
\STATE $\mathbf{r}_0 \gets \hat{\mathbf{s}}_o(\mathcal{L})$, $\hat{\mathbf{b}}_{\text{LP}}\gets \mathbf{0}$, $\mathcal{I}_0 \gets \emptyset$, $\xi_0 \gets 1$, $k \gets 1$.
\WHILE{$\xi_{k-1} \geq \xi$}
    \STATE $i \gets \underset{i \in \{1, \cdots, G^3\}}{\arg \max} \left| [\tilde{\bm{\Psi}}(\mathcal{L})]^H_{:,i} \mathbf{r}_{k-1} \right|$.
    \STATE $\mathcal{I}_k \gets \mathcal{I}_{k-1} \cup \{i\}$.
    \STATE $\mathbf{b}_k \gets [\tilde{\bm{\Psi}}(\mathcal{L})]_{:,\mathcal{I}_k}^\dagger \hat{\mathbf{s}}_o(\mathcal{L})$.
    \STATE $[\hat{\mathbf{b}}_{\text{LP}}]_{\mathcal{I}_k} \gets \mathbf{b}_k$.
    \STATE $\mathbf{r}_k \gets \hat{\mathbf{s}}_o(\mathcal{L}) - [\tilde{\bm{\Psi}}(\mathcal{L})]_{:,\mathcal{I}_k} \mathbf{b}_k$.
    \STATE $\xi_{k} \gets \| \mathbf{r}_k \|_2 / \| \hat{\mathbf{s}}_o(\mathcal{L}) \|_2$.
    \STATE $k \gets k+1$.
\ENDWHILE
\RETURN $\hat{\bm{\hbar}}(t) \gets (\tilde{\mathbf{w}}(t) \otimes \tilde{\mathbf{A}}) \hat{\mathbf{b}}_{\text{LP}}$.
\end{algorithmic}
\end{algorithm}

The computational complexity of the LEAP-OMP algorithm is now analyzed. In line 1, the linearization step involves only element-wise operations and exhibits no interdependence among different units, resulting in a complexity of $\mathcal{O}(1)$ under parallel computation. The complexity of line 5 is dominated by matrix multiplication, which is $\mathcal{O}(N_t L G^3) + \mathcal{O}(N_t L)$. The complexity of the least squares calculation in line 7 is constrained by the size of the set $\mathcal{I}_k$. Assuming the maximum number of iterations is $K$, the complexity of line 7 in the $k$-th iteration is $\mathcal{O}(N_t L k^2) \leq \mathcal{O}(N_t L K^2)$. Similarly, the combined complexity from line 9 to line 10 is bounded by $\mathcal{O}(N_t L K^2) + \mathcal{O}(N_t L)$. Consequently, the overall complexity of Algorithm \ref{alg_LEAP_OMP} is $\mathcal{O}(N_t L G^3 K) + \mathcal{O}(N_t L K) + \mathcal{O}(N_t L K^3)$.

Although the element-wise operations used in LEAP-OMP substantially reduce computational complexity, they neglect the inherent relationship between temporal and spatial resources. Consequently, LEAP-OMP achieves limited prediction accuracy. In low SNR scenarios, this accuracy limitation is masked by the dominant noise power and does not significantly affect prediction performance. However, the element-wise operations significantly degrade algorithm performance under high SNR conditions. The root cause of this issue lies in the fact that the inverse mapping from nonlinear to linear structures inherently constitutes a complex non-convex optimization problem, making it fundamentally challenging to balance complexity and accuracy. To address this, we propose an alternative method in Sec. \ref{sec_HCP_QUEST} to handle quadratic terms.

\subsection{Quadric Elimination-based Prediction} \label{sec_HCP_QUEST}
The distinctive feature of holograms lies in the fact that, while a hologram as a whole is not a linear function, its individual components can still be expressed as linear functions of different variables. This suggests that through appropriately designed sampling strategies, we can obtain predictions for the quadratic components within holograms. Building upon this idea, we develop the quadratic elimination-based prediction with OMP (QUEST-OMP) to extract linear components related to $\bm{\hbar}(t)$. Notably, the component extracted via quadric elimination is $\real{\mathbf{S}_{r,m}^*(\mathcal{L}) \circ \mathbf{S}_o(\mathcal{L})}$. Therefore, to obtain complete information, dual-path hologram sampling remains necessary within this strategy.

\begin{figure}[!t]
    \centering
    \includegraphics[width=\columnwidth]{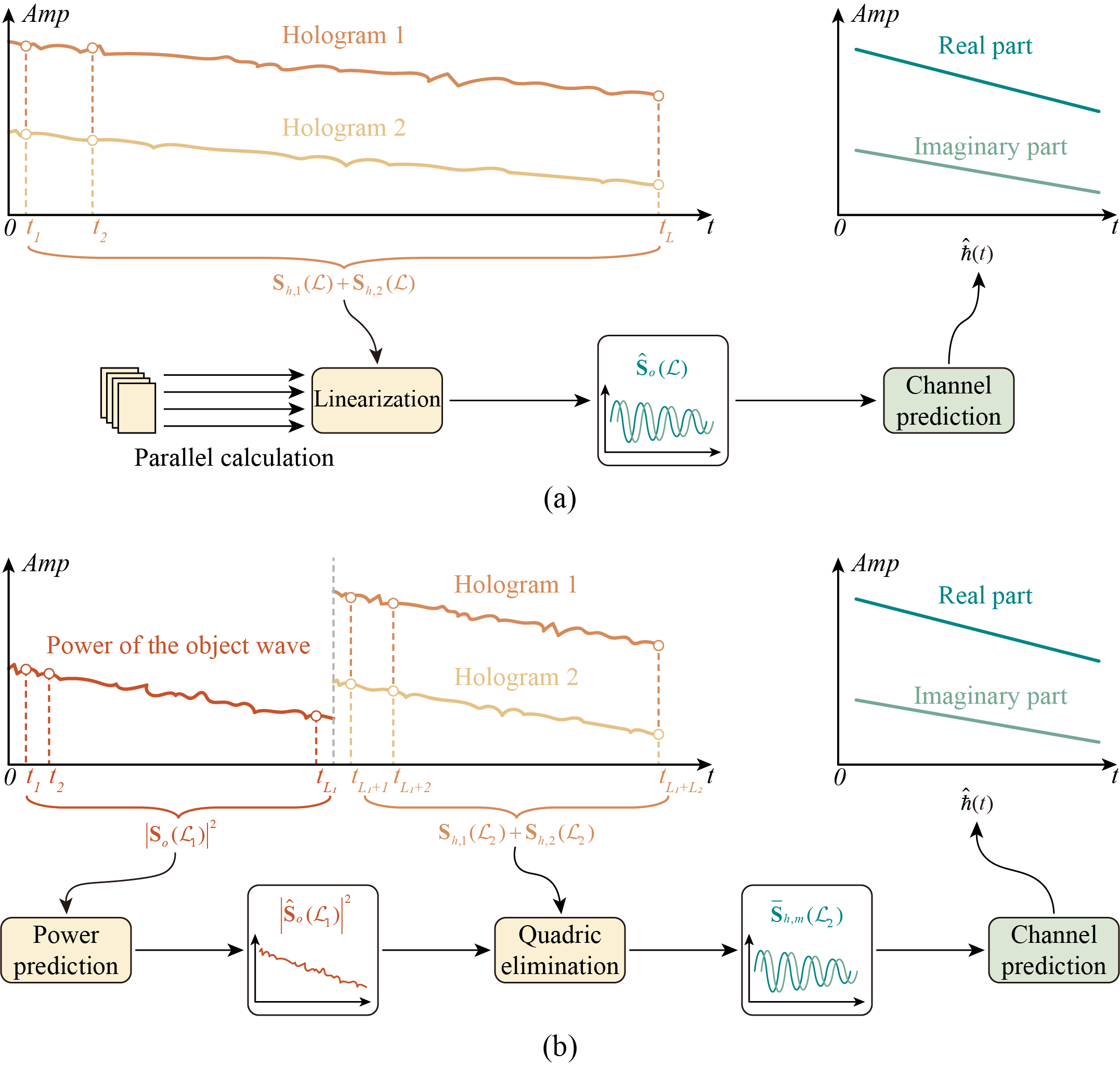}
    \caption{Workflow of proposed (a) LEAP-OMP algorithm, and (b) QUEST-OMP algorithm.}
    \label{fig_AlgFlow}
\end{figure}

The nonlinear characteristics of holograms mainly originate from their power components, which act as strong interference under high SNR conditions and severely degrade channel prediction performance. To eliminate this self-interference effect in holograms, we propose a two-stage channel prediction strategy, as shown in Fig. \ref{fig_AlgFlow}(b). In Stage 1, pure object wave power is collected without injecting reference waves, which serves to estimate the variation of object wave power in the subsequent stage. In Stage 2, a pre-designed reference wave sequence is injected to capture the hologram, while predictions of object wave power are used to mitigate the influence of the power terms. In the following, we illustrate this strategy using a time division approach as an example. For clarity, we define two time sets: $\mathcal{L}_1 \triangleq \{ t_1, t_2, \cdots, t_{L_1} \}$ and $\mathcal{L}_2 \triangleq \{t_{L_1+1}, t_{L_1+2}, \cdots, t_{L_1 + L_2}\}$, corresponding to the time resources used in Stage 1 and Stage 2, respectively. 

\textbf{Stage 1:} Utilizing the properties of matrix multiplication, the following equality holds: $(\mathbf{Ab})\circ(\mathbf{Cd}) = (\mathbf{A}^T\odot \mathbf{C}^T)^T(\mathbf{b}\otimes \mathbf{d})$. Therefore, the object wave power collected in Stage 1 can be expressed as
\begin{align}
    \vect{|\mathbf{S}_o(\mathcal{L}_1)|^2}
        =& \vect{\mathbf{S}_o(\mathcal{L}_1)} \circ \vect{\mathbf{S}_o^*(\mathcal{L}_1)} \nonumber \\
        =& (\bm{\Psi}(\mathcal{L}_1)\cdot\mathbf{b} + \mathbf{n}) \circ ((\bm{\Psi}^*(\mathcal{L}_1)\cdot\mathbf{b}^* + \mathbf{n}^*)\nonumber \\
        =& (\bm{\Psi}^T(\mathcal{L}_1) \odot \bm{\Psi}^H(\mathcal{L}_1))^T \cdot(\mathbf{b}\otimes\mathbf{b}^*) \nonumber \\
            &+ 2 \real{(\bm{\Psi}(\mathcal{L}_1)\mathbf{b})^* \circ \mathbf{n}} + |\mathbf{n}|^2.
\end{align}
Since $\mathbf{b} \otimes \mathbf{b}^*$ remains sparse, it is feasible to model the prediction of object wave power as a sparse signal recovery problem over $\mathbf{b} \otimes \mathbf{b}^*$. Under the quantized channel model, the dimension of the measurement matrix in this problem is $L_1 N_t \times G^6$, which increases explosively with higher quantization levels and results in prohibitively high computational complexity. Considering the practical challenges in algorithm deployment, we adopt the vector Prony method \cite{Yin:20JSAC}, a highly efficient sinusoidal signal prediction tool, to achieve the power prediction objective.

Here we briefly describe the principle of vector Prony. Suppose we have samples of a signal vector
\begin{align}
    \mathbf{y}(k) = \sum_{n=1}^N \bm{\alpha}_n e^{\gamma_n k}, 0 \leq k \leq K, \label{eq_yk}
\end{align}
where $\bm{\alpha}_n \in \mathbb{C}^{M\times1}$ is a coefficient vector. Define a monic polynomial of order N as
\begin{align}
    \mathsf{P}_{N}(z) 
        \triangleq \prod_{n=1}^N (z - e^{\gamma_n})
        =\sum_{n=0}^Np_nz^n,
\end{align}
where $e^{\gamma_n}$ are zeros of $P(z)$ and $p_N = 1$. Substituting $\mathbf{y}(k)$ into the polynomial $P(z)$ proves the following linear prediction relationship:
\begin{align}
    \mathbf{Y}\mathbf{p} = -\mathbf{y}(N), \label{eqVecProny}
\end{align}
where $\mathbf{Y}\!\triangleq\! [\mathbf{y}(0),\cdots, \mathbf{y}(N\!-\!1)]$ and $\mathbf{p} \triangleq [p_0, \cdots, p_{N-1}]^T$. Eq. (\ref{eqVecProny}) is the core of vector Prony-based signal prediction.

This method is equally applicable to the problem of power prediction. The power of $\mathbf{y}(k)$ is given by
\begin{align}
    |\mathbf{y}(k)|^2
        =& \left( \sum_{n_1=1}^N \bm{\alpha}_{n_1} e^{\gamma_{n_1} k} \right) \circ \left( \sum_{n_2=1}^N \bm{\alpha}_{n_2}^* e^{-\gamma_{n_2} k} \right) \nonumber \\
        =& \sum_{n_1 = 1}^{N} \sum_{n_2 = 1}^{N} (\bm{\alpha}_{n_1} \circ \bm{\alpha}_{n_2}^*) e^{(\gamma_{n_1} - \gamma_{n_2})k}. \label{eqYPow}
\end{align}
Equation (\ref{eqYPow}) shows that the underlying structure of $|\mathbf{y}(k)|^2$ corresponds to a superposition of multiple exponentially damped sinusoidal signals, which aligns with the class of signals predictable by the vector Prony method. We now apply this method to predict object wave power. Defining $\bm{\mathcal{I}}_o \triangleq \big[|\mathbf{s}_o(t_{1})|^2, \cdots, |\mathbf{s}_o(t_{L_1-1})|^2\big]$, we obtain the following algorithm for predicting $|\mathbf{S}_o(\mathcal{L}_2)|^2$.

\begin{algorithm}[!t]
\setstretch{1.35}
\caption{Vector Prony-based Power Prediction}
\label{alg_PowPrd}
\begin{algorithmic}[1]
\REQUIRE Samples of object wave power $|\mathbf{S}_o(\mathcal{L}_1)|^2$, number of prediction slots $L_2$.
\ENSURE Prediction of power $|\hat{\mathbf{S}}_o(\mathcal{L}_2)|^2$.
\STATE Initialize $\bm{\mathcal{I}}_o \gets [|\mathbf{s}_o(t_{1})|^2, \cdots, |\mathbf{s}_o(t_{L_1-1})|^2]$.
\STATE Compute prediction coefficients $\hat{\mathbf{p}} \gets -\bm{\mathcal{I}}_o^\dagger \cdot |\mathbf{s}_o(t_{L_1})|^2$.
\STATE Update $\bm{\mathcal{I}}_o \gets [|\mathbf{s}_o(t_{2})|^2, \cdots, |\mathbf{s}_o(t_{L_1})|^2]$.
\FOR{$i = 1, \cdots, L_2$}
    \STATE Predict the power as $|\hat{\mathbf{s}}_o(t_{L_1 + i})|^2 \gets -\bm{\mathcal{I}}_o \cdot \hat{\mathbf{p}}$.
    \STATE Update $[|\hat{\mathbf{S}}_o(\mathcal{L}_2)|^2]_{:,i} \gets |\hat{\mathbf{s}}_o(t_{L_1 + i})|^2$.
    \STATE Update $\bm{\mathcal{I}}_o \gets [|\mathbf{s}_o(t_{2+i})|^2, \cdots, |\hat{\mathbf{s}}_o(t_{L_1+i})|^2]$.
\ENDFOR
\RETURN $|\hat{\mathbf{S}}_o(\mathcal{L}_2)|^2$.
\end{algorithmic}
\end{algorithm}

The computational complexity of the least squares estimation in line 2 of Algorithm \ref{alg_PowPrd} is $\mathcal{O}(N_t (L_1-1)^2)$. In line 5, the complexity of power prediction is $\mathcal{O}(N_t (L_1-1))$. Since the complexity of Algorithm \ref{alg_PowPrd} is dominated by the computation of prediction coefficients and power prediction, the overall complexity is on the order of $\mathcal{O}(N_t (L_1-1)^2) + \mathcal{O}(N_t (L_1-1) L_2)$.

The vecProny method is slightly sensitive to noise. Fortunately, singular value decomposition (SVD) provides an effective and intuitive denoising approach for the vecProny method. Specifically, the Tufts-Kumaresan method \cite{Kumaresan:82TASSP} can be employed to denoise the input matrix of the vecProny method. The main idea is to apply SVD to power samples, and remove the contributions of small singular values.

Accurate prediction of the signal in Eq. \eqref{eq_yk} requires the vecProny polynomial to be at least of order $N$, and the number of temporal samples to be at least $N+1$. However, the simulations in \cite{Yin:20JSAC} show that, for the CDL-A model with 460 paths, an 8-order vecProny predictor is already sufficient to provide accurate CSI prediction under 60 km/h. In the following, we provide an analysis to explain the prediction accuracy of low-order vecProny predictors.

\begin{thm}
    Under noise-free conditions, the signal $\mathbf{y}(k)$ with $e^{\gamma_n} = e^{j 2\pi \omega_n \Delta t}$ is predicted using an $R$-order vecProny polynomial $\mathsf{P}_R(z)$ with zeros $e^{\tilde{\gamma}_r} = e^{j2\pi\tilde{\omega}_r \Delta t}$. Assuming that $\omega_n$ and $\tilde{\omega}_r$ both lie within the range $[-\omega_{\max}, \omega_{\max})$, the vecProny prediction error is bounded by
    \begin{align}
        \| \mathbf{e}_{\mathsf{P}} \|_2 \!
            = \! \| \mathbf{y}(R) - \hat{\mathbf{y}}(R) \|_2 \!
            \leq \! (4\pi \omega_{\max} \Delta t)^R \sum_{n=1}^N \| \boldsymbol{\alpha}_n \|_2.
    \end{align}
\end{thm}
\begin{IEEEproof}
    Based on vecProny prediction formula Eq. \eqref{eqVecProny}, the error is given by
    \begin{align}
        \mathbf{e}_{\mathsf{P}}
            = \mathbf{y}(R) - \hat{\mathbf{y}}(R)
            = \sum_{r=0}^{R} p_r \mathbf{y}(r)
            = \sum_{n=1}^N \boldsymbol{\alpha}_n \mathsf{P}_R(e^{\gamma_n}).
    \end{align}
    According to the inequality $|\sin x| \leq |x|$, we may obtain
    \begin{align}
        |e^{\gamma_n} - e^{\tilde{\gamma}_r}|
            =& 2|\sin(\pi(\omega_n - \tilde{\omega}_r)\Delta t)| \nonumber \\
            \leq& 2\pi |\omega_n - \tilde{\omega}_r| \Delta t
            \leq 4\pi \omega_{\max} \Delta t, \\
        |\mathsf{P}_R(e^{\gamma_n})|
            =& \prod_{r=1}^R |e^{\gamma_n} - e^{\tilde{\gamma}_r}|
            \leq (4\pi \omega_{\max} \Delta t)^R.
    \end{align}
    Therefore, 
    \begin{align}
        \| \mathbf{e}_{\mathsf{P}} \|_2 \!\!
            \leq \!\! \sum_{n=1}^N \! \| \boldsymbol{\alpha}_n \|_2 \! \cdot \! |\mathsf{P}_R(e^{\gamma_n})| \!\!
            \leq \!\! (\!4\pi \omega_{\max} \Delta t\!)^R \!\sum_{n=1}^N\! \|\! \boldsymbol{\alpha}_n \!\|_2,
    \end{align}
    which completes the proof.
\end{IEEEproof}
\begin{rmk}
    This theoretical result guarantees that a sufficiently high sampling frequency allows channel prediction to be performed using a low-order vecProny predictor and a small number of temporal samples.
\end{rmk}

\textbf{Stage 2:} Applying power elimination to the hologram based on predictions obtained in Stage 1, we may yield
\begin{align}
    \overline{\mathbf{S}}_{h,m}(\mathcal{L}_2)
        =& \mathbf{S}_{h,m}(\mathcal{L}_2) - |\mathbf{S}_{r,m}(\mathcal{L}_2)|^2 - |\hat{\mathbf{S}}_{o}(\mathcal{L}_2)|^2 \nonumber \\
        =& 2\real{\mathbf{S}_{r,m}^*(\mathcal{L}_2) \circ \mathbf{S}_{o}(\mathcal{L}_2)} + \mathbf{E}_p,
\end{align}
where $\mathbf{E}_p = |\mathbf{S}_{o}(\mathcal{L}_2)|^2 - |\hat{\mathbf{S}}_{o}(\mathcal{L}_2)|^2$ is the power prediction error. Substituting Eq. (\ref{eqSo}) and Eq. (\ref{eqHqnt}) into the above equation yields
\begin{align}
    \overline{\mathbf{S}}_{h,m}(\!\mathcal{L}_2\!) \!
        = \! 2\real{\!\mathbf{S}_{r,m}^*(\!\mathcal{L}_2\!) \circ \tilde{\bm{\mathcal{H}}}(\!\mathcal{L}_2\!)\!} \!+\! \overline{\mathbf{N}}_m \!+\! \overline{\mathbf{E}}_{q,m} \!+\! \mathbf{E}_p,
\end{align}
where $\overline{\mathbf{N}}_m \!\! = \!\! 2\real{\!\mathbf{S}_{r,m}^*\!(\!\mathcal{L}_2\!) \!\!\circ\!\! \mathbf{N}\!}$ and $\overline{\mathbf{E}}_{q,m} \!\! =\!\! 2\real{\!\mathbf{S}_{r,m}^*\!(\!\mathcal{L}_2\!) \!\!\circ\!\! \mathbf{E}_q\!}$. According to the equation $\vect{\!\mathbf{X}\!\circ\!\mathbf{Y}\!} \!=\! \diag{\!\vect{\!\mathbf{X}\!}\!} \vect{\!\mathbf{Y}\!}$, the vectorized form of $\overline{\mathbf{S}}_{h,m}(\mathcal{L}_2)$ is given by
\begin{align}
    \vect{\overline{\mathbf{S}}_{h,m}(\mathcal{L}_2)}
        =& 2\real{\bm{\mathcal{S}}_{r,m}^*(\mathcal{L}_2)\tilde{\bm{\Psi}}(\mathcal{L}_2) \tilde{\mathbf{b}}} \!+\! \overline{\mathbf{n}}_m \!+\! \overline{\mathbf{e}}_{q,m} \!+\! \mathbf{e}_p \nonumber \\
        \triangleq& \overline{\mathbf{s}}_{h,m}(\mathcal{L}_2), 
\end{align}
where $\bm{\mathcal{S}}_{r,m}(\mathcal{L}_2) \triangleq \diag{\vect{\mathbf{S}_{r,m}(\mathcal{L}_2)}}$. Using two hologram sequences, the following system of linear equations can be constructed:
\begin{align}
    \overline{\mathbf{s}}_h(\mathcal{L}_2)
        = \tilde{\bm{\Psi}}_{\text{QE}} \tilde{\mathbf{b}}_{\text{QE}} + \overline{\mathbf{n}} + \overline{\mathbf{e}}_{q} + \overline{\mathbf{e}}_p, \label{eq_shQE_all}
\end{align}
where $\overline{\mathbf{s}}_h(\mathcal{L}_2) = [\overline{\mathbf{s}}_{h,1}^T(\mathcal{L}_2),  \overline{\mathbf{s}}_{h,2}^T(\mathcal{L}_2)]^T$, $\tilde{\mathbf{b}}_{\text{QE}} = [\tilde{\mathbf{b}}^T, \tilde{\mathbf{b}}^H]^T$, $\overline{\mathbf{n}} = [\overline{\mathbf{n}}_1^T, \overline{\mathbf{n}}_2^T]^T$, $\overline{\mathbf{e}}_q = [\overline{\mathbf{e}}_{q,1}^T, \overline{\mathbf{e}}_{q,2}^T]^T$, $\overline{\mathbf{e}}_p = [\mathbf{e}_{p}^T, \mathbf{e}_{p}^T]^T$, and
\begin{align}
    \tilde{\bm{\Psi}}_{\text{QE}}
        =   \begin{bmatrix}
                \bm{\mathcal{S}}_{r,1}^*(\mathcal{L}_2)\tilde{\bm{\Psi}}(\mathcal{L}_2) & \bm{\mathcal{S}}_{r,1}(\mathcal{L}_2)\tilde{\bm{\Psi}}^*(\mathcal{L}_2) \\
                \bm{\mathcal{S}}_{r,2}^*(\mathcal{L}_2)\tilde{\bm{\Psi}}(\mathcal{L}_2) & \bm{\mathcal{S}}_{r,2}(\mathcal{L}_2)\tilde{\bm{\Psi}}^*(\mathcal{L}_2)
            \end{bmatrix}. \label{eq_PsiQE}
\end{align}
The delay vector can be obtained by solving the following sparse signal recovery problem
\begin{align}
    \hat{\mathbf{b}}_{\text{QE}}
        =& \underset{\tilde{\mathbf{b}}_{\text{QE}}}{\arg \min} \quad \| \tilde{\mathbf{b}}_{\text{QE}} \|_0, \nonumber \\
         & \mathrm{s.t.} \quad \frac{\| \overline{\mathbf{s}}_h(\mathcal{L}_2) -  \tilde{\bm{\Psi}}_{\text{QE}} \tilde{\mathbf{b}}_{\text{QE}} \|_2}{\| \overline{\mathbf{s}}_h(\mathcal{L}_2) \|_2} \leq  \xi.   
\end{align}
Finally, the CSI is predicted as
\begin{align}
    \hat{\bm{\hbar}}(t)
        = (\tilde{\mathbf{w}}(t) \otimes \tilde{\mathbf{A}}) [\hat{\mathbf{b}}_{\text{QE}}]_{1:G^3}.
\end{align}
The above sparse signal recovery problem is also solved by the OMP algorithm. The details of the QUEST-OMP are summarized in Algorithm \ref{alg_QUEST_OMP}.

\begin{algorithm}[!t]
\setstretch{1.35}
\caption{Quadric Elimination-based Prediction with OMP (QUEST-OMP)}
\label{alg_QUEST_OMP}
\begin{algorithmic}[1]
\REQUIRE Samples of object wave power $|\mathbf{S}_o(\mathcal{L}_1)|^2$, reference wave matrices $\mathbf{S}_{r,m}(\mathcal{L}_2)$, hologram matrices $\mathbf{S}_{h,m}(\mathcal{L}_2)$, measurement matrix $\tilde{\bm{\Psi}}_{\text{QE}}$, number of prediction slots $L_2$, and quantization level $G$.
\ENSURE Prediction of CSI $\hat{\bm{\hbar}}(t)$.
\STATE Get power prediction $|\hat{\mathbf{S}}_{o}(\mathcal{L}_2)|^2$ based on Algorithm \ref{alg_PowPrd}.
\STATE $\overline{\mathbf{s}}_{h,m}(\mathcal{L}_2) \gets \vect{\mathbf{S}_{h,m}(\mathcal{L}_2) \!-\! |\mathbf{S}_{r,m}(\mathcal{L}_2)|^2 \!-\! |\hat{\mathbf{S}}_{o}(\mathcal{L}_2)|^2}$.
\STATE $\overline{\mathbf{s}}_h(\mathcal{L}_2) \gets [\overline{\mathbf{s}}_{h,1}^T(\mathcal{L}_2),  \overline{\mathbf{s}}_{h,2}^T(\mathcal{L}_2)]^T$.
\STATE $\mathbf{r}_0 \gets \overline{\mathbf{s}}_h(\mathcal{L}_2)$, $\hat{\mathbf{b}}_{\text{QE}}\gets \mathbf{0}$, $\mathcal{I}_0 \gets \emptyset$, $\xi_0 \gets 1$, $k \gets 1$.
\WHILE{$\xi_{k-1} \geq \xi$}
    \STATE $i \gets \underset{i \in \{1, \cdots, 2G^3\}}{\arg \max} \left| [\tilde{\bm{\Psi}}_{\text{QE}}]^H_{:,i} \mathbf{r}_{k-1} \right|$.
    \STATE $\mathcal{I}_k \gets \mathcal{I}_{k-1} \cup \{i\}$.
    \STATE $\mathbf{b}_k \gets [\tilde{\bm{\Psi}}_{\text{QE}}]_{:,\mathcal{I}_k}^\dagger \overline{\mathbf{s}}_h(\mathcal{L}_2)$.
    \STATE $[\hat{\mathbf{b}}_{\text{QE}}]_{\mathcal{I}_k} \gets \mathbf{b}_k$.
    \STATE $\mathbf{r}_k \gets \overline{\mathbf{s}}_h(\mathcal{L}_2) - [\tilde{\bm{\Psi}}_{\text{QE}}]_{:,\mathcal{I}_k} \mathbf{b}_k$.
    \STATE $\xi_{k} \gets \| \mathbf{r}_k \|_2 / \| \overline{\mathbf{s}}_h(\mathcal{L}_2) \|_2$.
    \STATE $k \gets k+1$.
\ENDWHILE
\RETURN $\hat{\bm{\hbar}}(t) \gets (\tilde{\mathbf{w}}(t) \otimes \tilde{\mathbf{A}}) [\hat{\mathbf{b}}_{\text{QE}}]_{1:G^3}$.
\end{algorithmic}
\end{algorithm}

As discussed in Sec. \ref{sec_HCP_QUEST} Stage 1, the power prediction in line 1 has a computational complexity on the order of $\mathcal{O}(N_t (L_1-1)^2) + \mathcal{O}(N_t (L_1-1) L_2)$. Similar to the complexity analysis for Algorithm \ref{alg_LEAP_OMP}, the complexity from line 5 to line 13 is bounded by $\mathcal{O}(4N_t L_2 G^3 K) + \mathcal{O}(2N_t L_2 K) + \mathcal{O}(2N_t L_2 K^3)$ when the maximum number of iterations $K$ is given. Hence, the total complexity of the QUEST-OMP method is $\mathcal{O}(N_t (L_1-1)^2) + \mathcal{O}(N_t (L_1-1) L_2) + \mathcal{O}(4N_t L_2 G^3 K) + \mathcal{O}(2N_t L_2 K) + \mathcal{O}(2N_t L_2 K^3)$.

This quadratic elimination-based channel prediction strategy offers considerable flexibility in terms of resource allocation schemes and power prediction methods. Regarding resource allocation schemes, this paper mainly discusses time-division modes, while space-division approaches are also feasible for extremely large-scale arrays. To facilitate understanding of the design philosophy underlying the proposed channel prediction strategy, we employ the vector Prony method for power prediction due to its conceptual simplicity. Furthermore, using super-resolution parameter prediction methods such as the multi-dimensional matrix pencil (MDMP) \cite{Li:23TWC} holds strong potential for improving power prediction accuracy.

\section{Design of Reference Wave Matrices} \label{sec_DesMtx}
Enhancing channel prediction performance through measurement matrix design is a key topic in compressed sensing theory. As shown in Eq. (\ref{eq_PsiQE}), the measurement matrix in holographic communication integrates the distribution characteristics of the reference wave, thus offering new dimension for measurement matrix design. In this section, we first derive a design criterion for reference waves based on an analysis of mutual coherence matrix. Subsequently, we propose multiple distinct reference wave matrix designs, categorized as deterministic and stochastic structures.

\subsection{Mutual Coherence}
Beyond measurement matrix designs that aim to satisfy the restricted isometry property (RIP), reducing the overall coherence of the measurement matrix for a given equivalent dictionary also serves as an effective means to enhance compressed sensing performance \cite{Foucart:13Springer, Li:13TSP}. The approach that employs mutual coherence as the primary design metric seeks to improve prediction accuracy by minimizing the correlation between any two columns of the measurement matrix, which is equivalent to requiring the mutual coherence matrix to approximate the identity matrix as closely as possible. In the following, we derive the design criterion for reference wave matrices that minimize mutual coherence under the given quantization dictionary $\tilde{\bm{\Psi}}(\mathcal{L}) = \tilde{\mathbf{W}}(\mathcal{L}) \otimes \tilde{\mathbf{A}}$.

Define the mutual coherence matrix of $\tilde{\bm{\Psi}}_{\text{QE}}$ as $\mathbf{C} \triangleq \tilde{\bm{\Psi}}_{\text{QE}}^H\tilde{\bm{\Psi}}_{\text{QE}} / (L_2 N_t^2) \in \mathbb{C}^{2G^3 \times 2G^3}$. According to Eq. (\ref{eq_PsiQE}), the structure of $\mathbf{C}$ is
\begin{align}
    \mathbf{C} \!
        = \! \frac{1}{L_2 N_t^2} \!\!
            \begin{bmatrix}
                \tilde{\bm{\Psi}}^H(\mathcal{L}_2) \bm{\mathcal{S}}_\ddagger \tilde{\bm{\Psi}}(\mathcal{L}_2) 
                & \tilde{\bm{\Psi}}^H(\mathcal{L}_2) \bm{\mathcal{S}}_\dagger \tilde{\bm{\Psi}}^*(\mathcal{L}_2) \\
                \tilde{\bm{\Psi}}^T(\mathcal{L}_2) \bm{\mathcal{S}}_\dagger^* \tilde{\bm{\Psi}}(\mathcal{L}_2)
                & \tilde{\bm{\Psi}}^T(\mathcal{L}_2) \bm{\mathcal{S}}_\ddagger \tilde{\bm{\Psi}}^*(\mathcal{L}_2)
            \end{bmatrix}\!\!,
\end{align}
where
\begin{align}
    \bm{\mathcal{S}}_\dagger
        =& \bm{\mathcal{S}}_{r,1}^2(\mathcal{L}_2) + \bm{\mathcal{S}}_{r,2}^2(\mathcal{L}_2), \\
    \bm{\mathcal{S}}_\ddagger
        =& |\bm{\mathcal{S}}_{r,1}(\mathcal{L}_2)|^2 + |\bm{\mathcal{S}}_{r,2}(\mathcal{L}_2)|^2.
\end{align}
Thus, to make $\mathbf{C}$ approximate the identity matrix as closely as possible, the reference wave matrix should satisfy the following constraint:
\begin{subnumcases}{}
    \bm{\mathcal{S}}_\dagger = \bm{\mathcal{S}}_{r,1}^2(\mathcal{L}_2) + \bm{\mathcal{S}}_{r,2}^2(\mathcal{L}_2) \to \mathbf{0}, \label{eq_CtnQua} \\
    \bm{\mathcal{S}}_\ddagger = |\bm{\mathcal{S}}_{r,1}(\mathcal{L}_2)|^2 + |\bm{\mathcal{S}}_{r,2}(\mathcal{L}_2)|^2 \to \mathbf{I}. \label{eq_CtnAmp}
\end{subnumcases}
In the complex plane, the sum of two vectors equals zero only if they share the same magnitude and exhibit a phase difference of $\pi$. Therefore, Eq. (\ref{eq_CtnQua}) requires the two reference waves to maintain a quadrature phase relationship. Since $\bm{\mathcal{S}}_\ddagger$ is a diagonal matrix and occupies a diagonal block position in $\mathbf{C}$, Eq. (\ref{eq_CtnAmp}) mainly influences the diagonal entries of $\mathbf{C}$, representing a relatively weak constraint. Based on the analysis above, the following design criterion can be established.
\begin{ctn} \label{ctn_Quad}
    For holographic channel prediction under uniform time sampling, the two reference waves fed into each unit of the HIS should have equal amplitude and a phase difference of $\pi/2$, i.e., $\mathbf{S}_{r,2}(\mathcal{L}_2) = \mathbf{S}_{r,1}(\mathcal{L}_2) \cdot e^{\pm j\pi/2}$, to ensure complete recovery of all path responses.
\end{ctn}

Regarding reference waves as basis vectors in the signal space, the hologram approximately represents the projection of the object wave onto the corresponding basis vectors. A set of non-orthogonal basis vectors will destroy the isotropy of the noise and weaken the information content along certain observation directions, ultimately leading to a loss of prediction accuracy. Therefore, such mutual coherence optimization does not necessarily yield significant performance gains in all scenarios. As shown in the simulation results presented in Sec. \ref{sec_NumRes}, under high-SNR conditions the impact of correlated noise on prediction accuracy diminishes, and consequently the performance gain brought by orthogonal reference waves is less pronounced than that at low SNR.

Note that this criterion only requires the reference waves on the same unit to be mutually orthogonal. Adjusting their amplitude and phase across space-time resources can improve prediction accuracy. Below, we present several reference wave matrix designs based on deterministic and stochastic structures, respectively. Under the maximum power constraint, the amplitude is limited to $\underline{A}$ in the subsequent designs, i.e., $\| \mathbf{S}_{r,m}(\mathcal{L}_2) \|_{F} / (L_2 N_t) \leq \underline{A}$.

\begin{figure*}[!t]
    \centering
    \includegraphics[width=.9\textwidth]{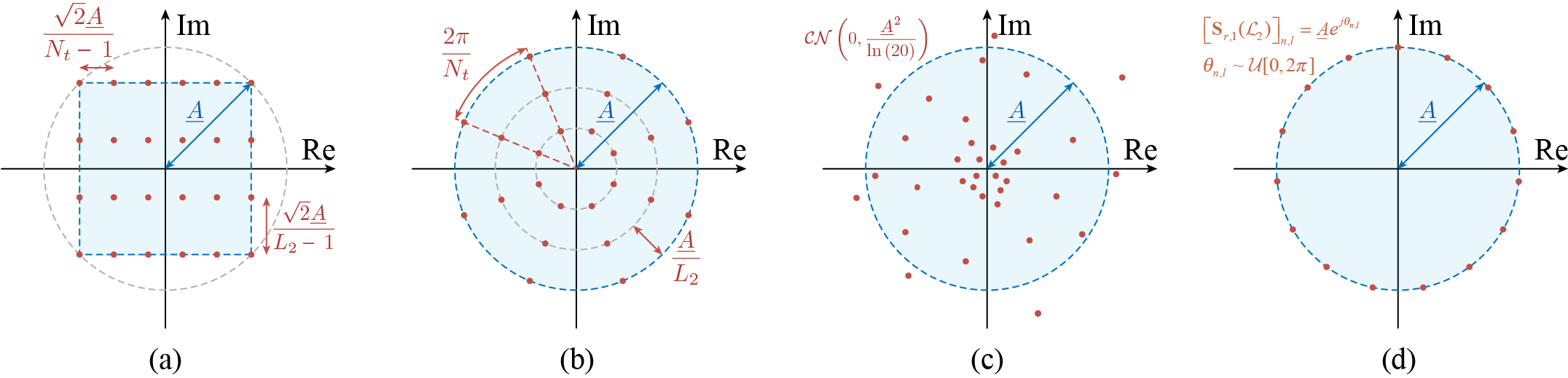}
    \caption{Schematic of the reference wave matrix structure with (a) uniform planar array-set, (b) uniform concentric circular array-set, (c) complex Gaussian distribution, and (d) uniform distribution in phase.}
    \label{fig_RefStruct}
\end{figure*}

\subsection{Deterministic Structure}
Under maximum power constraints, the reference wave matrix is confined to a circular region of radius $\underline{A}$ in the complex plane. To fully exploit this region, its entries are designed to be uniformly distributed across the complex plane with distinct patterns. Accordingly, two deterministic structures are designed based on the UPA-set and uniform concentric circular array (UCCA)-set, respectively, as shown in Fig. \ref{fig_RefStruct}(a)-(b).

\begin{enumerate}
    \item UPA-Set: In this setup, the entries are distributed in a manner analogous to a uniform planar array, forming a uniform distribution within a square region of side length $\sqrt{2} \underline{A}$, as shown in Fig. \ref{fig_RefStruct}(a). The $(n,l)$-th entry of the basic reference wave matrix $\mathbf{S}_{r,1}(\mathcal{L}_2)$ is expressed as
    \begin{align}
        [\mathbf{S}_{r,1}(\!\mathcal{L}_2\!)]_{n,l} \!
            = \! \underline{A} e^{j\!\frac{3\pi}{4}} \!\!+\!\! \frac{\sqrt{2}\underline{A}(\!n \!-\! 1\!)}{N_t - 1} \!-\! j\!\frac{\sqrt{2}\underline{A}(\!l\!-\!1\!)}{L_2 \!-\! 1}\!.
    \end{align}
    
    \item UCCA-Set: This setup can be viewed as performing uniform sampling over the entire circular region, with a spatial arrangement resembling that of a uniform concentric circular array, as illustrated in Fig. \ref{fig_RefStruct}(b). The set of amplitude and phase values for $\mathbf{S}_{r,1}(\mathcal{L}_2)$ is
    \begin{align}
        [\mathbf{S}_{r,1}(\mathcal{L}_2)]_{n,l}
            = \frac{\underline{A} l}{L_2} \cdot \exp{\left( j\frac{2\pi n}{N_t} \right)}.
    \end{align}
\end{enumerate}

\subsection{Stochastic Structure}
Similar to the concept of random matrices in compressed sensing theory, introducing randomness into the structure of reference wave matrices can reduce mutual coherence and improve prediction performance. In the following, two randomized designs are introduced.

\begin{enumerate}
    \item Complex Gaussian: In this design, the entries of the basic reference matrix $\mathbf{S}_{r,1}(\mathcal{L}_2)$ follow a zero-mean circularly symmetric complex Gaussian distribution, as shown in Fig. \ref{fig_RefStruct}(c). To maximize the probability that the entry distribution satisfies the maximum power constraint, we design the variance of the Gaussian distribution such that 95\% of the samples fall within the circular region of radius $\underline{A}$. Using the properties of the complex Gaussian distribution, $[\mathbf{S}_{r,1}(\mathcal{L}_2)]_{n,l}$ is generated as
    \begin{align}
        [\mathbf{S}_{r,1}(\mathcal{L}_2)]_{n,l}
            \sim \mathcal{CN}\left( 0,\frac{\underline{A}^2}{\ln(20)} \right).
    \end{align}
    
    \item Uniform Distribution: In practical engineering applications, achieving a complex Gaussian distribution requires additional high-resolution phase-shifting and attenuation operations, which can be difficult to realize precisely. To address this issue, we relax the randomness requirement for the reference wave matrix by introducing randomness only in its phase, as illustrated in Fig. \ref{fig_RefStruct}(d). Specifically, for $[\mathbf{S}_{r,1}(\mathcal{L}_2)]_{n,l} = \underline{A} \cdot \exp(j\theta_{n,l})$, the phase follows a uniform distribution over $[0, 2\pi)$.
\end{enumerate}

\section{Performance Analysis} \label{sec_PrfAnl}
In this section, we analyze the performance lower bound of the proposed QUEST-OMP method. Since the algorithm performance primarily depends on power prediction error and quantization error, we analyze the asymptotic error of power prediction and employ an oracle predictor to derive a theoretical performance lower bound.

\subsection{Oracle Predictor}
The oracle predictor of $\bm{\hbar}(t)$ predicts the CSI under the assumption that the 3D steering matrix $\mathbf{A}$ and the Doppler shift $\omega_p$ are perfectly known. Using Eq. (\ref{eq_vecdH}), the hologram in the oracle predictor can be rewritten as
\begin{align}
    \overline{\mathbf{s}}_h(\mathcal{L}_2)
        = \bm{\Psi}_{\text{QE}} \mathbf{b}_{\text{QE}} + \overline{\mathbf{n}} + \overline{\mathbf{e}}_p, \label{eq_sQE_orl}
\end{align}
where $\mathbf{b}_{\text{QE}} = [\mathbf{b}_o^T, \mathbf{b}_o^H]^T$ and
\begin{align}
    \bm{\Psi}_{\text{QE}}
        =   \begin{bmatrix}
                \bm{\mathcal{S}}_{r,1}^*(\mathcal{L}_2) \bm{\Psi}_o(\mathcal{L}_2) & \bm{\mathcal{S}}_{r,1}(\mathcal{L}_2) \bm{\Psi}_o^*(\mathcal{L}_2) \\
                \bm{\mathcal{S}}_{r,2}^*(\mathcal{L}_2) \bm{\Psi}_o(\mathcal{L}_2) & \bm{\mathcal{S}}_{r,2}(\mathcal{L}_2) \bm{\Psi}_o^*(\mathcal{L}_2)
            \end{bmatrix}.
\end{align}
The oracle predictor estimates $\mathbf{b}_{\text{QE}}$ via least squares estimation, expressed as
\begin{align}
    \hat{\mathbf{b}}_{\text{QE}}
        = \bm{\Psi}_{\text{QE}}^\dagger \overline{\mathbf{s}}_h(\mathcal{L}_2)
        = \left( \bm{\Psi}_{\text{QE}}^H \bm{\Psi}_{\text{QE}} \right)^{-1} \bm{\Psi}_{\text{QE}}^H \overline{\mathbf{s}}_h(\mathcal{L}_2). \label{eq_b_orl}
\end{align}
Then the oracle prediction of $\bm{\hbar}(t)$ is given by
\begin{align}
    \hat{\bm{\hbar}}_o(t)
        = (\mathbf{w}(t) \odot \mathbf{A}) [\hat{\mathbf{b}}_{\text{QE}}]_{\mathcal{P}},
\end{align}
where $\mathcal{P} \triangleq \{1, 2, \cdots, P\}$. 

\subsection{Performance Lower-Bound}
As shown in Eq.~(\ref{eq_shQE_all}), QUEST-OMP performance is mainly determined by the quantization error $\overline{\mathbf{e}}_q$, the power prediction error $\overline{\mathbf{e}}_p$, and degenerate noise $\overline{\mathbf{n}}$. Before Theorem~\ref{thm_LwrBnd}, we introduce two lemmas to analyze the asymptotic power-prediction performance and the statistical properties of $\overline{\mathbf{n}}$.

For notational convenience, let $\mathbf{y}(t_l) \triangleq |\bm{\hbar}(t_l)|^2$ denote the noise-free object wave power, $\tilde{\mathbf{y}}(t_l)$ the denoised object wave power, and $\hat{\mathbf{y}}(t_l)$ the power prediction obtained by the vecProny method. In addition, the following assumptions are made on the power sampling.

\begin{asp} \label{asp_Den}
    After denoising the historical power sampling, the error between the denoised power $\tilde{\mathbf{y}}(t_l)$ and the original power $\mathbf{y}(t_l)$ asymptotically tends to zero as the number of array elements increases, i.e.,
    \begin{align}
        \lim_{N_t \to \infty} \max_{t_l \in \mathcal{L}_1} \frac{\| \tilde{\mathbf{y}}(t_l) - \mathbf{y}(t_l) \|_2}{\sqrt{N_t}} 
            = \lim_{N_t \to \infty} \epsilon_y
            = 0. \label{eqAspDen}
    \end{align}
\end{asp}
\begin{rmk}
    Under the finite-path channel model, the noise-free power is a superposition of finitely many spatial harmonics. Additional array elements thus provide more observations sharing the same spectral structure, enabling joint spatial denoising. The denoising performance bound for line spectral estimation, characterized in Theorem 1 of \cite{Tang:15TIT}, tends to zero as the number of samples increases.
\end{rmk}

\begin{asp}
    Denote the noise-free power matrix as $\mathbf{Y}(\mathcal{L}_1) \triangleq [\mathbf{y}(t_1), \cdots, \mathbf{y}(t_{L_1 - 1})]$, and require that the normalized Gram matrix of $\mathbf{Y}(\mathcal{L}_1)$ has a uniformly positive lower bound on its smallest eigenvalue, i.e.,
    \begin{align}
        \lambda_{\min}\left( \mathbf{Y}(\mathcal{L}_1)^H \mathbf{Y}(\mathcal{L}_1) / N_t \right)
            \geq \gamma > 0. \label{eqAspOrg}
    \end{align}
\end{asp}
\begin{rmk}
    This assumption equivalently requires the vecProny input data to be persistently exciting and numerically stable, ensuring that the power prediction problem is well-posed and stably solvable.
\end{rmk}

\begin{lem} \label{lem_Err_Prony}
    If the denoised power samples satisfy Eq. \eqref{eqAspDen} and the noise-free power samples satisfy Eq. \eqref{eqAspOrg}, then for each fixed prediction step $t_l' \in \mathcal{L}_2$,
    \begin{align}
        \lim_{N_t \to \infty} \| \hat{\mathbf{y}}(t_l') - \mathbf{y}(t_l') \|_2 / \sqrt{N_t} = 0.
    \end{align}
\end{lem}
\begin{IEEEproof}
    The proof can be found in Appendix \ref{apx_Err_Prony}.
\end{IEEEproof}

\begin{rmk}
    Lemma \ref{lem_Err_Prony} shows that the vector Prony method is an asymptotically error-free prediction tool. Besides increasing the number of antennas to improve power prediction accuracy, applying singular value decomposition (SVD) to the sampling matrix and discarding components corresponding to small singular values also provides an effective means of noise reduction \cite{Kumaresan:82TASSP}.
\end{rmk}

\begin{lem} \label{lem_PSD}
    $\overline{\mathbf{n}}$ follows a zero-mean degenerate Gaussian distribution, with autocorrelation matrix given by
    \begin{align}
        \mathbb{E}[\overline{\mathbf{n}} \overline{\mathbf{n}}^H]
            =& \sigma^2 \bm{\mathcal{S}}_r(\mathcal{L}_2) \bm{\mathcal{S}}_r^H(\mathcal{L}_2),
    \end{align}
    where 
    \begin{align}
        \bm{\mathcal{S}}_r(\mathcal{L}_2)
            \triangleq \begin{bmatrix}
                \bm{\mathcal{S}}_{r,1}^*(\mathcal{L}_2) & \bm{\mathcal{S}}_{r,1}(\mathcal{L}_2) \\
                \bm{\mathcal{S}}_{r,2}^*(\mathcal{L}_2) & \bm{\mathcal{S}}_{r,2}(\mathcal{L}_2)
            \end{bmatrix}.
    \end{align}
\end{lem}
\begin{IEEEproof}
    The proof can be found in Appendix \ref{apx_PSD}.
\end{IEEEproof}
\begin{rmk}
    Noise distribution is a key distinction between holographic and conventional communication systems in signal processing. For classical holographic workflows such as LEAP-OMP, the noise follows a chi-square distribution with 2 DoF \cite{Huang:26TWC}. In contrast, QUEST-OMP uses power prediction to eliminate most quadratic noise terms, so its dominant noise remains Gaussian.
\end{rmk}

\begin{thm} \label{thm_LwrBnd}
    For reference wave matrices satisfying Eq. (\ref{eq_CtnQua}) and Eq. (\ref{eq_CtnAmp}), the asymptotic normalized mean squared error of the oracle predictor is lower-bounded by
    \begin{align}
        \lim_{N_t \to \infty}\!\! \mathbb{E}\!\!\left[\!\! \frac{\| \! \hat{\bm{\hbar}}_o(t) \!-\! \bm{\hbar}(t) \|_2^2}{\| \bm{\hbar}(t) \! \|_2^2} \!\!\right] \!\!
            \geq \!\! \frac{ 2 \sigma^2\!P^2 }{ \|\!\bm{\hbar}(t)\!\|_2^2 } \!\cdot\! \frac{\lambda_{\min}\!\left( \! \bm{\Psi}^H\!(t) \bm{\Psi}(t) \! \right)}{\trace{\!\bm{\Psi}_{\text{QE}}^H \bm{\Psi}_{\text{QE}}\!}},
    \end{align}
\end{thm}
\begin{IEEEproof}
    The proof can be found in Appendix \ref{apx_LwrBnd}.
\end{IEEEproof}

\section{Numerical Results} \label{sec_NumRes}
This section presents simulation results for the proposed mobile channel sensing architecture. We adopt the 3GPP CDL model with two scattering clusters of 20 rays each at a 3.5~GHz center carrier. The HIS is an $8 \times 8$ array of single-polarized radiation units. In the simulations, 10 uniform temporal samples are taken per symbol period, yielding 20 temporal samples over two symbol periods. QUEST-OMP uses a ninth-order vecProny predictor in the first symbol period for power prediction and performs CSI prediction in the second symbol period. The angle and Doppler quantization levels are both set to $G = 24$, and the OMP stopping threshold is $\xi = 10^{-4}$. The prediction error is defined as
\begin{align}
    \text{NMSE} 
        = 10 \log \left\{ \mathbb{E}\left[ \frac{\|\hat{\bm{\hbar}}(t) - \bm{\hbar}(t) \|_2^2}{\| \bm{\hbar}(t) \|_2^2} \right] \right\},
\end{align}
where the expectation is taken over time.

\begin{table}[!t]
    \centering
    \caption{Power Consumption of Devices Measured in Milliwatt}
    \label{tab_Pow}
    \setlength{\tabcolsep}{5pt}
    \begin{tabular}{c c c c c c c c c}
        \toprule
            $P_{\text{H}}$ & $P_{\text{M}}$ & $P_{\text{C}}$ \cite{Kang:15TCS} & $P_{\text{LO}}$ & $P_{\text{BB}}$ & $P_{\text{ED}}$ \cite{Ying:18ISCAS} & $P_{\text{LNA}}$ & $P_{\text{AGC}}$  \\
        \midrule
            3 & 0.3 & 0.00155 & 22.5 & 200 & 0.0769 & 5.4 & 2 \\
        \bottomrule
    \end{tabular}
\end{table}

\begin{figure}[!t]
    \centering
    \includegraphics[width=.7\columnwidth]{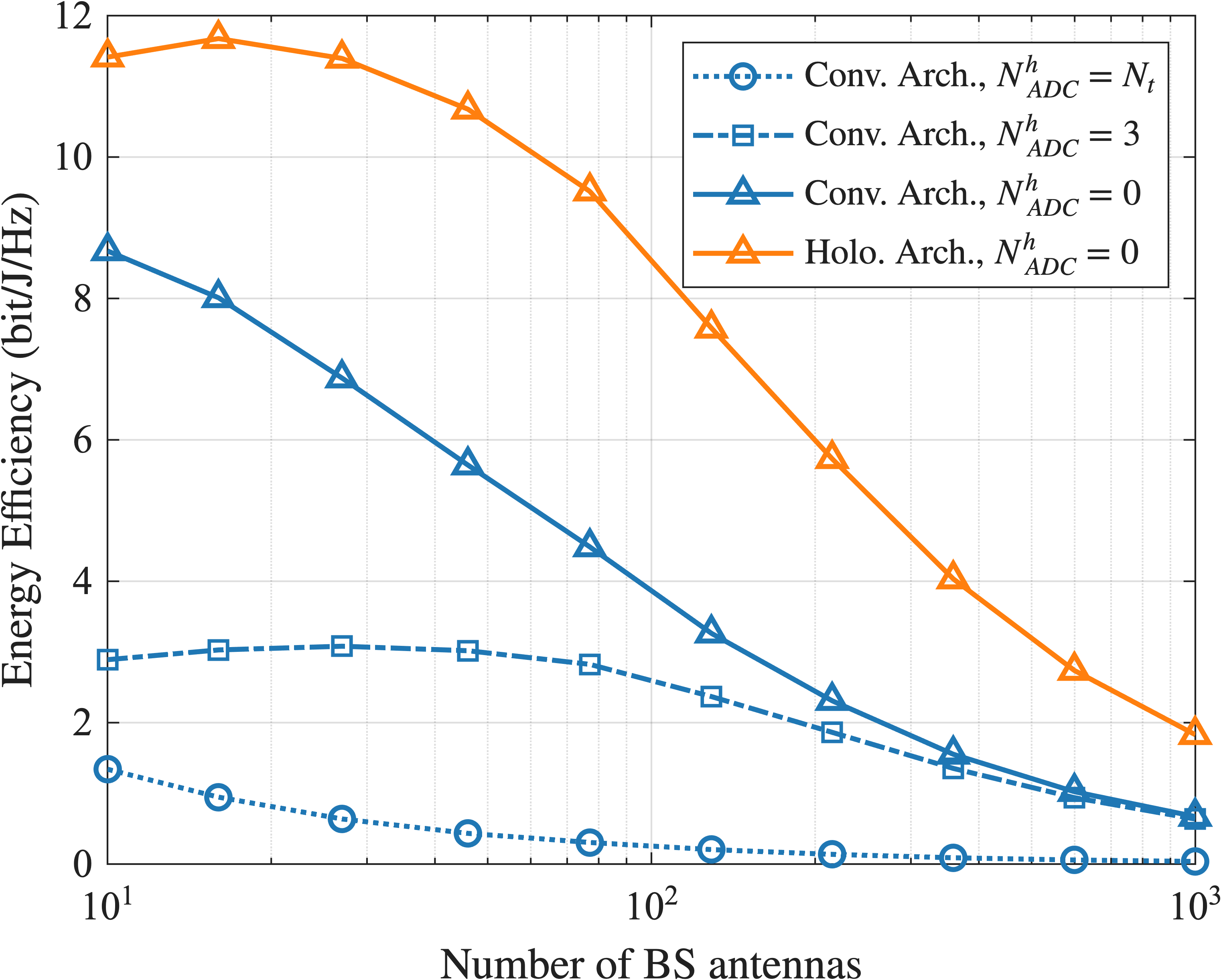}
    \caption{Comparison of the energy efficiency between conventional and holographic architectures.}
    \label{fig_SimEE}
\end{figure}

Fig. \ref{fig_SimEE} compares the EE between conventional and holographic architectures. The EE is defined as $\eta \triangleq \mathbb{E}[\log_2(1 + \text{SNR})]/P_{\text{total}}$, measured in bit/Joule/Hz. It should be noted that the ADC resolution affects the achievable spectral efficiency of the system. Therefore, to ensure a fair comparison of the EE between holographic and conventional systems under ADC architectures with different resolutions, an EE metric that accounts for the ADC resolution is constructed following \cite{Zhang:17JSAC}.

In this comparison, the conventional architecture is modeled as a massive MIMO system with mixed ADCs \cite{Zhang:17JSAC}, while the holographic system uses only low-resolution ADCs. The energy consumption models are constructed as follows.\footnote{$P_{\text{LO}}, P_{\text{BB}}, P_{\text{LNA}}, P_{\text{H}}, P_{\text{M}}, P_{\text{AGC}}, P_{\text{ADC}}^h, P_{\text{ADC}}^l, P_{\text{C}}, P_{\text{ED}}$ denote the power consumption of the LO, baseband processor, LNA, buffer, mixer, automatic gain control, high (low)-resolution ADC, combiner, and ED, respectively.}
\begin{align}
    P_{\text{total}}^{\text{conv}}
        =& P_{\text{LO}} + P_{\text{BB}} + N_t (P_{\text{LNA}} + P_{\text{H}} + P_{\text{M}}) \nonumber \\
         &+\! 2N_{\text{ADC}}^h (\!P_{\text{AGC}} \!+\!\! P_{\text{ADC}}^h\!) \!+\! 2N_{\text{ADC}}^l (\!P_{\text{AGC}} \!+\!\! P_{\text{ADC}}^l\!), \\
    P_{\text{total}}^{\text{holo}}
        =& P_{\text{LO}} \!+\! P_{\text{BB}} \!+\! N_{\text{LNA}} P_{\text{LNA}} \!\!+\! 2 N_t ( P_{\text{C}} \!\!+\! P_{\text{ED}} \!\!+\! P_{\text{ADC}}^l),
\end{align}
where $N_{\text{ADC}}^{h (l)}$ is the number of high (low)-resolution ADCs. To compensate for the reference wave energy loss after the power divider, the holographic system is equipped with $N_{\text{LNA}}$ low noise amplifiers (LNAs). For given quantization bits, the ADC power is $P_{\text{ADC}} = \text{FOM} \cdot f_s \cdot 2^b$, where $f_s$ is the sampling rate \cite{Walden:99JSAC}. The power consumption of the remaining devices is summarized in Table \ref{tab_Pow}. Simulation results in Fig. \ref{fig_SimEE} verify that the proposed holographic architecture significantly improves physical-layer energy efficiency.

\begin{figure}[!t]
    \centering
    \includegraphics[width=.7\columnwidth]{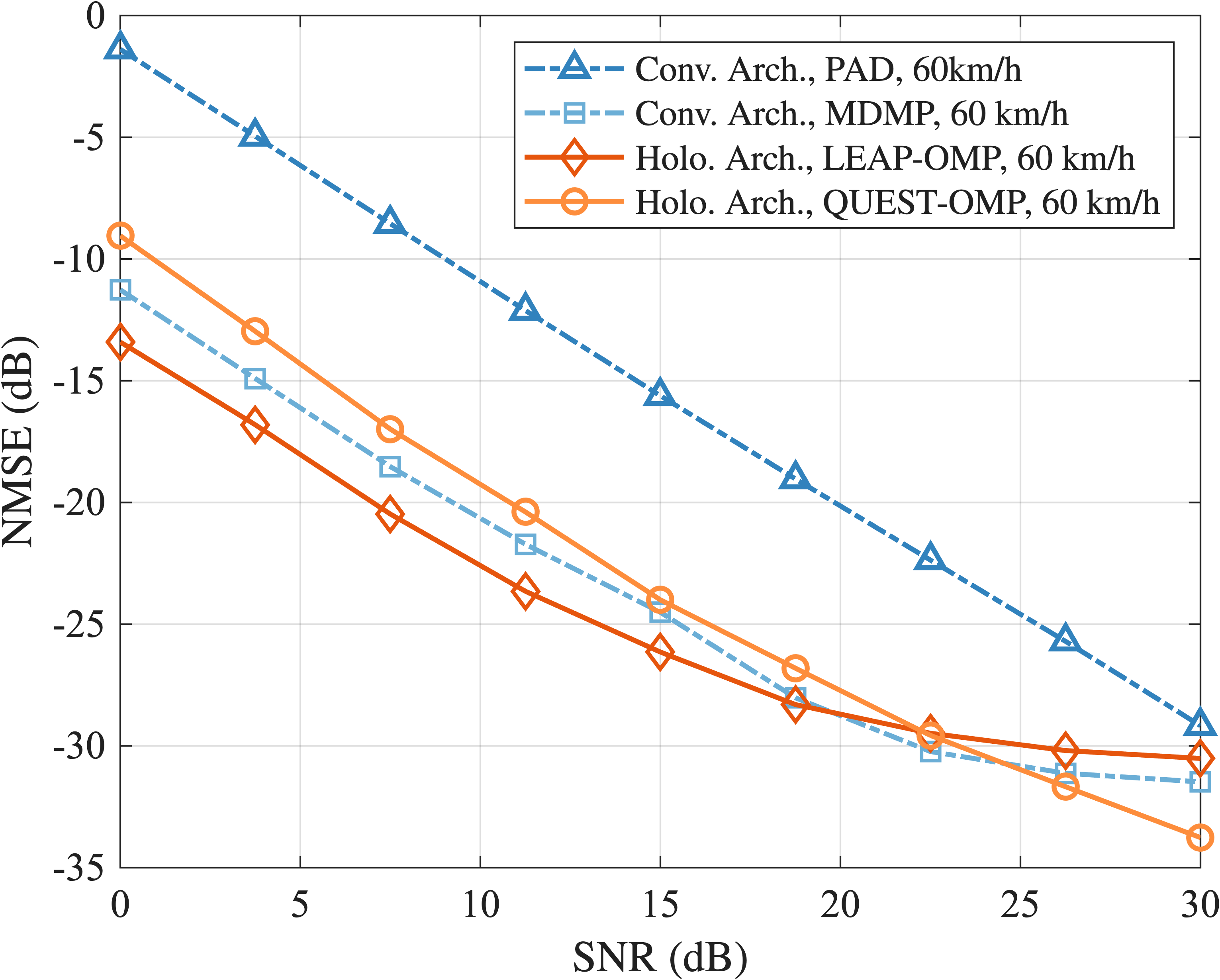}
    \caption{Comparison of performance between conventional and holographic channel prediction methods.}
    \label{fig_SimComp}
\end{figure}

Fig.~\ref{fig_SimComp} compares conventional and holographic channel prediction methods. Under identical temporal sampling, the holographic method substantially outperforms the Prony-based angular-delay domain (PAD) method \cite{Yin:20JSAC} and performs comparably to MDMP \cite{Li:23TWC}. Given the EE benefits of the holographic architecture, this demonstrates considerable potential of proposed mobile channel sensing architecture.

\begin{figure}[!t]
    \centering
    \includegraphics[width=\columnwidth]{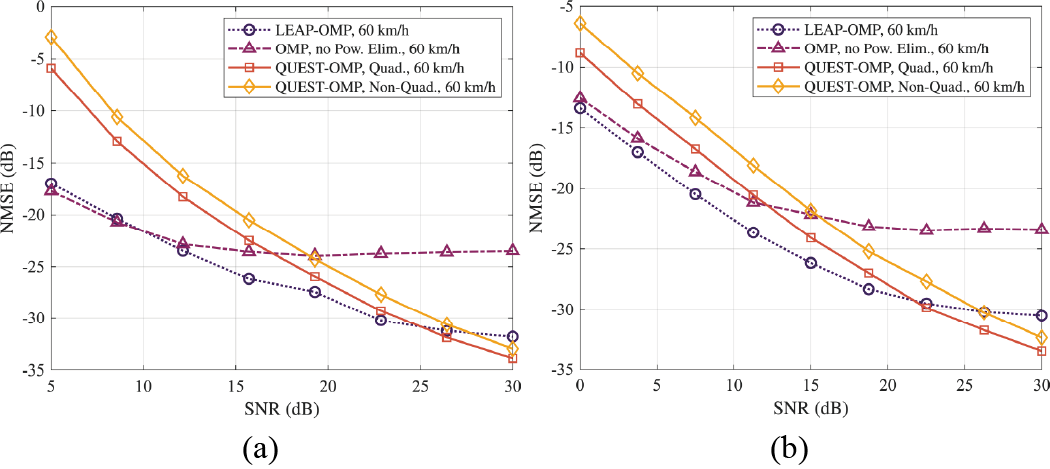}
    \caption{Performance comparison of different strategies for holographic channel prediction under (a) near-field channels and (b) far-field channels.}
    \label{fig_SimSNR}
\end{figure}

Fig. \ref{fig_SimSNR} compares the channel prediction performance of OMP, vector Prony, LEAP-OMP, and QUEST-OMP. We validated the proposed algorithms in both near-field and far-field scenarios. Under near-field conditions, the steering vector needs to be adjusted as \cite{Li:24TWC}
\begin{align}
    \mathbf{a}_{\mathrm{near}}(\varphi_p, \vartheta_p, r_p)
            = \mathrm{diag}\{ \mathbf{a}(r_p) \} \cdot  \mathbf{a}(\varphi_p, \vartheta_p),
\end{align}
where $\mathbf{a}(r_p)$ is defined as
\begin{align}
    \mathbf{a}(r_p) \!
        &=  \!\!
            \begin{bmatrix} \!
                e^{-\!j\! \frac{2\pi}{\lambda} \! \frac{\Upsilon(\!1,1\!) \!-\! \Psi(\!1,1\!)^2}{2r_p} } \!&\!\!\!\! \cdots \!\!\!\!&\! e^{-\!j\! \frac{2\pi}{\lambda} \! \frac{\Upsilon(\!N_h,N_v\!) \!-\! \Psi(\!N_h,N_v\!)^2}{2r_p} } \!
            \end{bmatrix}^T\!\!\!\!\!, \\
    \Upsilon(\!s_h, s_v\!)
        &= \!\! D_h^2 (s_h - \frac{N_h}{2})^2 + D_v^2 (s_v - \frac{N_v}{2})^2, \\
    \Psi(\!s_h, s_v\!)
        &= \!\! \varphi_p D_h (s_h - \frac{N_h}{2}) + \vartheta_p D_v (s_v - \frac{N_v}{2}).
\end{align}
As shown in Fig.~\ref{fig_SimSNR}, directly applying OMP to holograms fails to achieve accurate channel prediction at high SNRs. This is because the object-wave power components introduce severe self-interference at high SNR, consistent with the analysis in Sec.~\ref{sec_Mdl_Sys}. Comparing LEAP-OMP and QUEST-OMP shows that the former does not fully exploit the spatial DoF in holograms, causing its performance gain to saturate at high SNR. To validate the proposed design criterion for the reference wave matrix, the methods labeled ``Quad.'' and ``Non-Quad.'' are configured to satisfy and violate Criterion~\ref{ctn_Quad}, respectively. Simulations confirm that this criterion effectively improves prediction accuracy, yielding a 3~dB gain.

\begin{figure}[!t]
    \centering
    \includegraphics[width=\columnwidth]{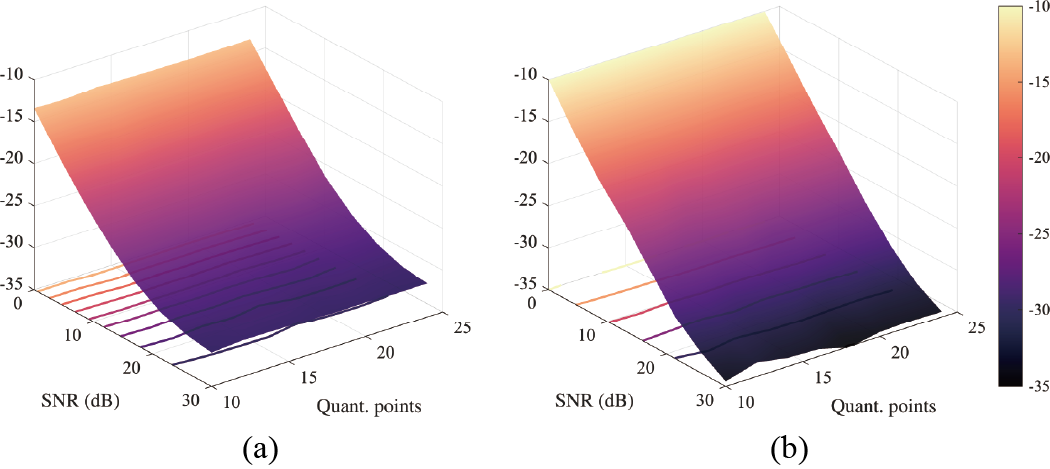}
    \caption{Channel prediction error as a function of SNR and quantization level for (a) LEAP-OMP and (b) QUEST-OMP.}
    \label{fig_SimQnt}
\end{figure}

The impact of varying the angle quantization level on the prediction performance of LEAP-OMP and QUEST-OMP is shown in Fig. \ref{fig_SimQnt}. In the OMP iterations, we use the normalized measurement residual as the stopping criterion, which causes the support set selected from the dictionary to prioritize the overall CSI estimation accuracy rather than the accuracy of specific parameters. Therefore, in terms of CSI prediction error, proposed algorithms exhibit robustness over a wide range of quantization levels.

\begin{figure}[!t]
    \centering
    \includegraphics[width=.7\columnwidth]{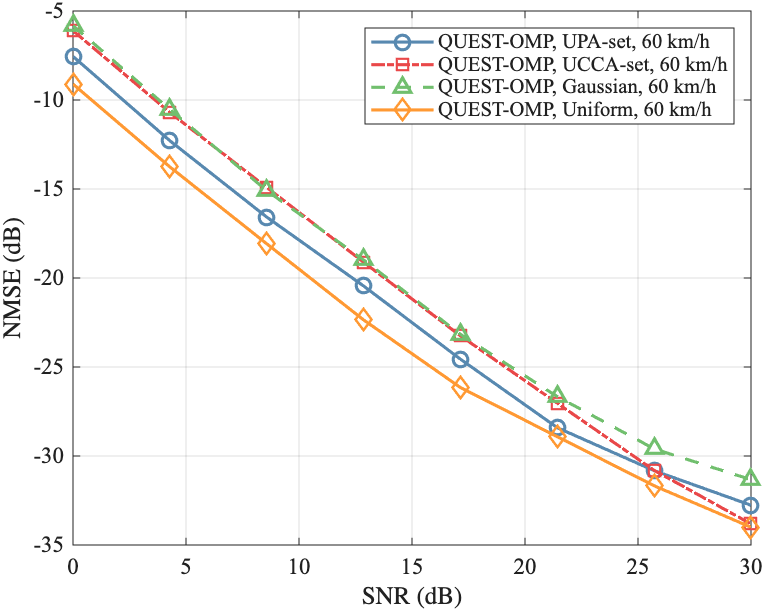}
    \caption{Influence of reference wave matrix configurations on the prediction performance of QUEST-OMP.}
    \label{fig_SimRef}
\end{figure}

Fig.~\ref{fig_SimRef} shows how different reference wave matrices affect QUEST-OMP at varying SNRs. Average power is a key factor. Unlike conventional compressed-sensing MIMO systems, Gaussian reference matrices perform worse in holographic systems because their zero-mean distribution concentrates most samples near the complex-plane origin, underutilizing high-power regions. The uniform distribution attains the highest average power and consistently performs best among the four configurations. The UCCA-set achieves accuracy comparable to uniform designs at high SNRs.

\begin{figure}[!t]
    \centering
    \includegraphics[width=.7\columnwidth]{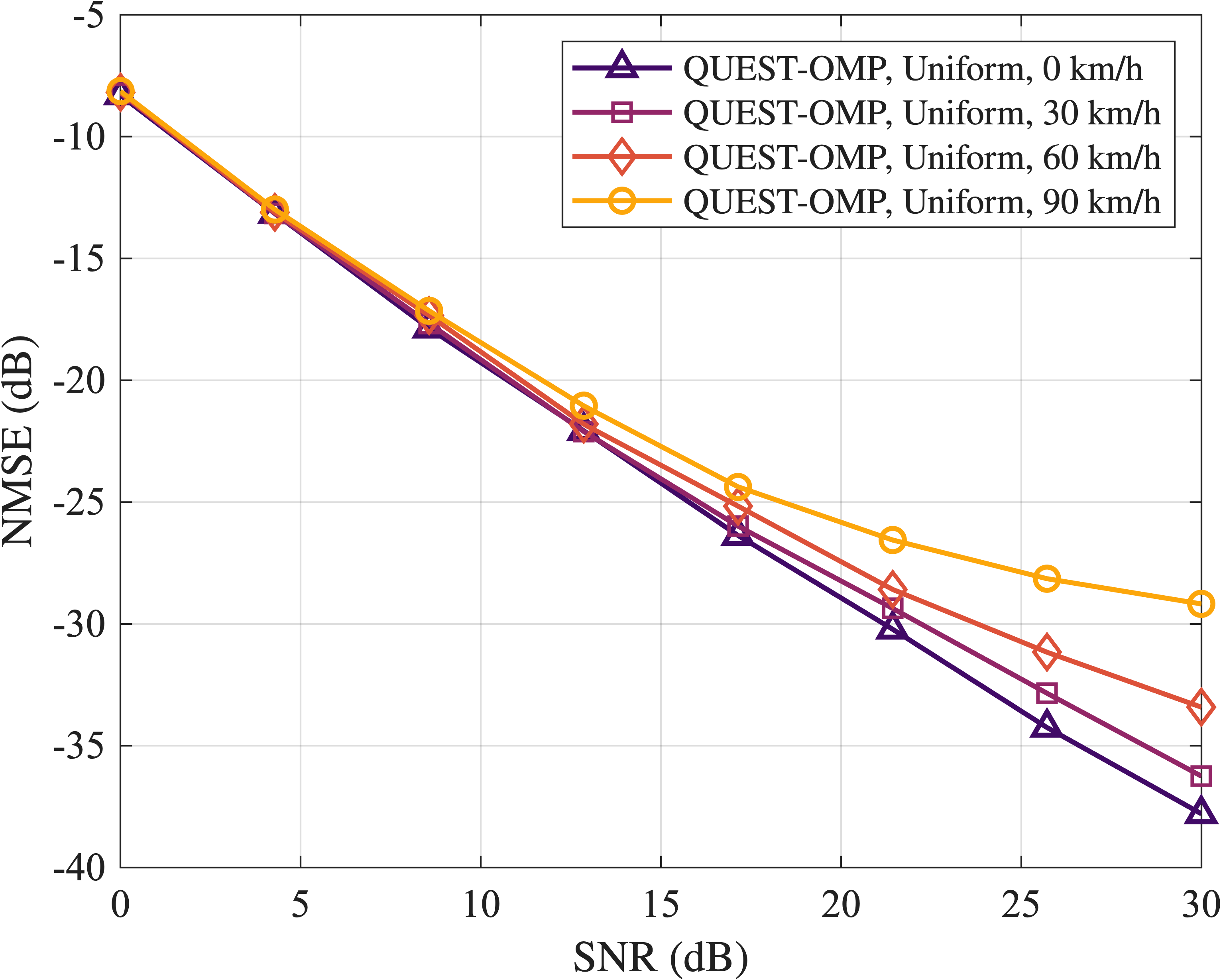}
    \caption{The channel prediction error of the QUEST-OMP method across different UE speeds.}
    \label{fig_SimSpeed}
\end{figure}

Fig. \ref{fig_SimSpeed} shows the performance of the QUEST-OMP method across varying UE speeds as the SNR ranges from 0 dB to 30 dB. It can be observed that the proposed method maintains relatively accurate CSI prediction even in high-mobility scenarios.

\begin{figure}[!t]
    \centering
    \includegraphics[width=.7\columnwidth]{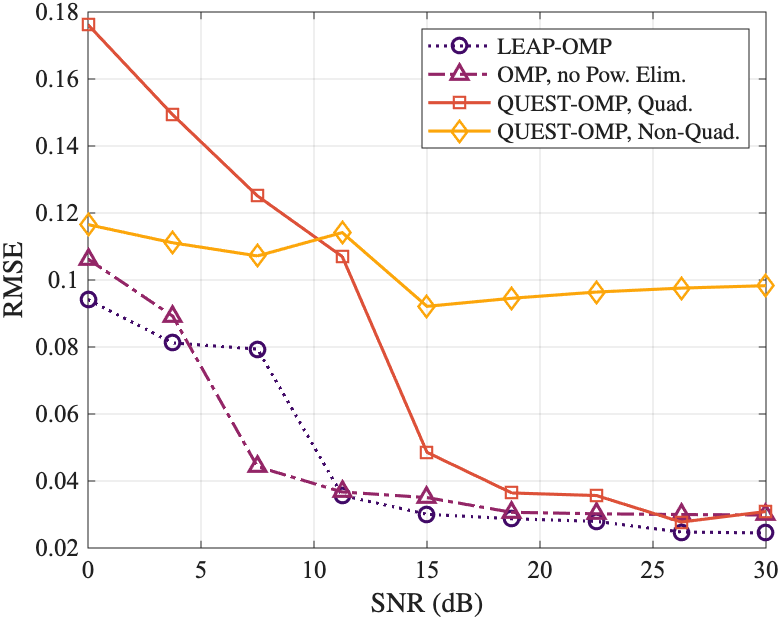}
    \caption{RMSE of delay estimation under different holographic prediction strategies.}
    \label{fig_SimTau}
\end{figure}

Fig. \ref{fig_SimTau} shows the root mean square error (RMSE) of the delay estimations $\hat{\mathbf{b}}$ obtained by proposed algorithms. The simulation results show that the proposed method can achieve relatively accurate delay estimation.

\section{Conclusion}\label{sec_Concl}
We propose a mobile channel sensing framework for channel prediction in holographic communication systems. Built on a dual-path hologram sampling hardware design, it overcomes the limitations of classical holographic approaches in mobile scenarios and enables linear processing tools for nonlinear data, revealing a new direction for enhancing prediction performance through reference wave matrix design. Within this framework, we present two compressed sensing-based holographic channel prediction methods. Design criteria for the reference wave matrix are derived to minimize mutual coherence, and several practical configurations are provided. Simulations verify the effectiveness of the proposed methods and the simplified architecture for mobile channel sensing.

\appendices
\section{Proof of Lemma \ref{lem_Err_Prony}} \label{apx_Err_Prony}
According to the introduction of the vecProny method in Sec. \ref{sec_HCP_QUEST}, the original power matrix satisfies the following prediction equations:
\begin{align}
    \mathbf{y}(t_{l + K})
            = -\sum_{k = 0}^{K - 1} p_k \mathbf{y}(t_{l + k}), \label{eq_Prony_y}
\end{align}
where $K=L_1-1$ is the prediction order and $p_k$ is the Prony polynomial coefficient. Let $\mathbf{e}_y(t_l)\triangleq\tilde{\mathbf{y}}(t_l)-\mathbf{y}(t_l)$ denote the denoising error. In matrix form, $\tilde{\mathbf{Y}}(\mathcal{L}_1)=\mathbf{Y}(\mathcal{L}_1)+\mathbf{E}_y(\mathcal{L}_1)$. By the denoising upper bound in Eq.~\eqref{eqAspDen}, the norm of the denoising error matrix satisfies
\begin{align}
    \| \mathbf{E}_y(\mathcal{L}_1) \|_2
        \leq \| \mathbf{E}_y(\mathcal{L}_1) \|_F
        \leq \sqrt{K N_t} \epsilon_{y}. \label{eq_EyUp}
\end{align}
From Eq.~\eqref{eqAspOrg}, the singular value of $\mathbf{Y}(\mathcal{L}_1)$ is bounded by
\begin{align}
    \sigma_{\min}^2(\mathbf{Y}(\mathcal{L}_1)) \!
        =& \!\lambda_{\min}(\mathbf{Y}(\mathcal{L}_1)^H \mathbf{Y}(\mathcal{L}_1)) \nonumber \\
        =& \!N_t \cdot \lambda_{\min}\left( \mathbf{Y}(\mathcal{L}_1)^H \mathbf{Y}(\mathcal{L}_1) / N_t \right) \!
        \geq \! N_t \gamma. \label{eq_sigYLow}
\end{align}
By the singular value perturbation inequality, we obtain
\begin{align}
    |\sigma_{\min}(\tilde{\mathbf{Y}}(\mathcal{L}_1)) - \sigma_{\min}(\mathbf{Y}(\mathcal{L}_1))|
        \leq \| \mathbf{E}_y(\mathcal{L}_1) \|_2.
\end{align}
Combining Eq. \eqref{eq_EyUp} and \eqref{eq_sigYLow}, we may further derive
\begin{align}
    \sigma_{\min}\!(\!\tilde{\mathbf{Y}}\!(\!\mathcal{L}_1\!)\!) \!\!
        \geq \! \sigma_{\min}\!(\!\mathbf{Y}\!(\!\mathcal{L}_1\!)\!) \!\!-\!\! \|\! \mathbf{E}_y\!(\!\mathcal{L}_1\!) \!\|_2 \!
        \geq \!\! \sqrt{\!N_t \gamma} \!-\!\! \sqrt{\!K \! N_t} \epsilon_y.
\end{align}
Since $\lim\limits_{N_t \to \infty} \epsilon_y = 0$, the norm of $\tilde{\mathbf{Y}}(\mathcal{L}_1)^{\dagger}$ is bounded by
\begin{align}
    \| \tilde{\mathbf{Y}}(\mathcal{L}_1)^{\dagger} \|_2
        = 1 / \sigma_{\min}(\tilde{\mathbf{Y}}(\mathcal{L}_1))
        \leq 2 / \sqrt{N_t \gamma}.
\end{align}
Based on Eq. \eqref{eqVecProny}, the Prony coefficient vector is estimated as $\hat{\mathbf{p}} = -\tilde{\mathbf{Y}}(\mathcal{L}_1)^\dagger \cdot \tilde{\mathbf{y}}(t_{L_1})$. Combining Eq. \eqref{eq_Prony_y}, the error between the estimated and true coefficients can be expressed as
\begin{align}
    \hat{\mathbf{p}} - \mathbf{p}
        =& -\tilde{\mathbf{Y}}(\mathcal{L}_1)^\dagger \cdot \tilde{\mathbf{y}}(t_{L_1}) - \tilde{\mathbf{Y}}(\mathcal{L}_1)^\dagger \cdot \tilde{\mathbf{Y}}(\mathcal{L}_1) \mathbf{p} \nonumber \\
        =& -\tilde{\mathbf{Y}}(\mathcal{L}_1)^\dagger \left[ \tilde{\mathbf{y}}(t_{L_1}) + \mathbf{Y}(\mathcal{L}_1) \mathbf{p} + \mathbf{E}_y(\mathcal{L}_1) \mathbf{p} \right] \nonumber \\
        =& -\tilde{\mathbf{Y}}(\mathcal{L}_1)^\dagger [ \mathbf{e}_y(t_{L_1}) + \mathbf{E}_y(\mathcal{L}_1) \mathbf{p} ].
\end{align}
Thus, the norm of coefficient estimation error is bounded by
\begin{align}
    \| \hat{\mathbf{p}} - \mathbf{p} \|_2
        &\leq \| \tilde{\mathbf{Y}}(\mathcal{L}_1)^\dagger \|_2 ( \| \mathbf{e}_y(t_{L_1}) \|_2 + \| \mathbf{E}_y(\mathcal{L}_1) \mathbf{p} \|_2 ) \nonumber \\
        &\leq 2 (1 + \sqrt{K} \|\mathbf{p}\|_2 ) \epsilon_y / \sqrt{\gamma}. \label{eq_err_p}
\end{align}

Let $\mathbf{y}_{\mathrm{in}}(t)$ denote the input signal for vecProny-based power prediction. The power prediction error can be expressed as
\begin{align}
    &\frac{\| \hat{\mathbf{y}}(t_l') - \mathbf{y}(t_l') \|_2}{\sqrt{N_t}}
        = \frac{\left\| \sum_{k} \left[ \hat{p}_k \mathbf{y}_{\mathrm{in}}(t_{l+k}) - p_{k} \mathbf{y}(t_{l+k}) \right] \right\|_2}{\sqrt{N_t}} \nonumber \\
    &\leq \! \sum_{k} \! |\hat{p}_k| \frac{\| \mathbf{y}_{\mathrm{in}}(t_{l+k}) \!-\! \mathbf{y}(t_{l+k}) \|_2}{\sqrt{N_t}}
        \!+\! \sum_{k} \! |\hat{p}_k \!-\! p_k| \frac{\| \mathbf{y}(t_{l+k}) \|_2}{\sqrt{N_t}} \nonumber \\
    &\leq \| \hat{\mathbf{p}} \|_1 \max_{k \in \mathcal{K}} e_{\mathrm{in}}(t_{l+k}) + \|\hat{\mathbf{p}} - \mathbf{p}\|_1 B^2,
\end{align}
where $\mathcal{K} \triangleq \{0, 1, \cdots, K-1\}$, $e_{\mathrm{in}}(t_{l+k}) \triangleq \| \mathbf{y}_{\mathrm{in}}(t_{l+k}) - \mathbf{y}(t_{l+k}) \|_2 / \sqrt{N_t}$ and $B = \sum_{p=1}^P |\beta_p|$. In the following, we will prove by mathematical induction that this error asymptotically tends to zero as $N_t$ increases.

When predicting $\mathbf{y}(t_{L_1 + 1})$, all input powers $\mathbf{y}_{\mathrm{in}}$ fall within the denoised power samples $\tilde{\mathbf{y}}$. By Assumption \ref{asp_Den}, it follows 
\begin{align}
    \lim\limits_{N_t \to \infty} \max\limits_{k \in \mathcal{K}} e_{\mathrm{in}}(t_{l+k}) 
        = \lim\limits_{N_t \to \infty} \epsilon_y = 0. \label{eq_err_in}
\end{align}
Based on Eq. \eqref{eq_err_p} and the norm inequality, we obtain
\begin{align}
    0 \leq \lim_{N_t \to \infty} \| \hat{\mathbf{p}} - \mathbf{p} \|_1 
      \leq \lim_{N_t \to \infty} \sqrt{K} \| \hat{\mathbf{p}} - \mathbf{p} \|_2 
      = 0.
\end{align}
Therefore, the power prediction error at time $t_{L_1+1}$ asymptotically tends to zero. 

For predicting $\mathbf{y}(t_{L_1+2})$, only the power at $t_{L_1+1}$ is newly predicted. The remaining input powers still come from the denoised samples. As shown previously, the new prediction error tends asymptotically to zero, so Eq.~\eqref{eq_err_in} still holds. Similar steps show that the power prediction error at $t_{L_1+2}$ tends to zero. Mathematical induction over a finite number of prediction steps then proves Lemma~\ref{lem_Err_Prony}. $\hfill\IEEEQED$

\section{Proof of Lemma \ref{lem_PSD}} \label{apx_PSD}
To compute $\mathbb{E}[\overline{\mathbf{n}}\,\overline{\mathbf{n}}^H]$, we first analyze the statistical properties of $\mathbf{n}_{\dagger}\triangleq[\mathbf{n}^T,\mathbf{n}^H]^T$. Since $\mathbf{n}\sim\mathcal{CN}(\mathbf{0},\sigma^2\mathbf{I}_{N_tL_2})$, its autocorrelation and pseudo-autocorrelation matrices are $\mathbb{E}[\mathbf{n}\mathbf{n}^H]=\sigma^2\mathbf{I}_{N_tL_2}$ and $\mathbb{E}[\mathbf{n}\mathbf{n}^T]=\mathbf{0}_{N_tL_2}$, respectively. Hence, the autocorrelation matrix of $\mathbf{n}_{\dagger}$ is
\begin{align}
    \mathbb{E}[\mathbf{n}_{\dagger} \mathbf{n}_{\dagger}^H]
        = \mathbb{E}\left\{ \begin{bmatrix}
            \mathbf{n} \mathbf{n}^H & \mathbf{n} \mathbf{n}^T \\
            \mathbf{n}^* \mathbf{n}^H & \mathbf{n}^* \mathbf{n}^T
        \end{bmatrix}\right\}
        = \sigma^2 \mathbf{I}_{2N_t L_2}.
\end{align}
Since $\overline{\mathbf{n}}_m \!\!=\!\! \vect{\!\overline{\mathbf{N}}_m\!} \!\!=\!\! 2 \real{\!\bm{\mathcal{S}}_{r,m}^*(\!\mathcal{L}_2\!) \mathbf{n}\!}$, $\overline{\mathbf{n}}$ can be rewritten as
\begin{align}
    \overline{\mathbf{n}}
        = \begin{bmatrix}
            \bm{\mathcal{S}}_{r,1}^*(\mathcal{L}_2) & \bm{\mathcal{S}}_{r,1}(\mathcal{L}_2) \\
            \bm{\mathcal{S}}_{r,2}^*(\mathcal{L}_2) & \bm{\mathcal{S}}_{r,2}(\mathcal{L}_2)
        \end{bmatrix} \begin{bmatrix}
            \mathbf{n} \\ \mathbf{n}^*
        \end{bmatrix}
        = \bm{\mathcal{S}}_r(\mathcal{L}_2) \mathbf{n}_\dagger.
\end{align}
Accordingly, $\mathbb{E}[\overline{\mathbf{n}} \overline{\mathbf{n}}^H]$ is given by
\begin{align}
    \mathbb{E}[\overline{\mathbf{n}} \overline{\mathbf{n}}^H]
        =& \mathbb{E}[\bm{\mathcal{S}}_r(\mathcal{L}_2) \mathbf{n}_\dagger \mathbf{n}_\dagger^H \bm{\mathcal{S}}_r^H(\mathcal{L}_2)] \nonumber \\
        =& \bm{\mathcal{S}}_r(\mathcal{L}_2\!) \mathbb{E}[\mathbf{n}_\dagger \mathbf{n}_\dagger^H] \bm{\mathcal{S}}_r^H(\mathcal{L}_2\!) \!\!
        = \!\! \sigma^2 \bm{\mathcal{S}}_r(\mathcal{L}_2\!) \bm{\mathcal{S}}_r^H(\mathcal{L}_2\!).
\end{align}
Thus, Lemma \ref{lem_PSD} is proved. $\hfill\IEEEQED$

\section{Proof of Theorem \ref{thm_LwrBnd}} \label{apx_LwrBnd}
Based on the Rayleigh-Ritz ratio, the NMSE is given by
\begin{align}
    \mathbb{E}\!\!\left[\!\!\frac{\| \hat{\bm{\hbar}}_o(t) \!\!-\!\! \bm{\hbar}(t) \|_2^2}{\|\bm{\hbar}(t)\|_2^2}\!\!\right] \!\!\!
        &= \!\mathbb{E}\left[\frac{\| \bm{\Psi}(t) \cdot ([\hat{\mathbf{b}}_{\text{QE}}]_{\mathcal{P}} - \mathbf{b}_o) \|_2^2}{\|\bm{\hbar}(t)\|_2^2}\right] \nonumber \\
        &= \!\frac{1}{2} \mathbb{E}\left[\frac{\| \bm{\Psi}_a(t) \cdot (\hat{\mathbf{b}}_{\text{QE}} - \mathbf{b}_{\text{QE}}) \|_2^2}{\|\bm{\hbar}(t)\|_2^2}\right] \nonumber \\
        &\geq \! \frac{\lambda_{\min}\!\!\left(\! \bm{\Psi}_a^H\!(t) \bm{\Psi}_a(t) \!\right)}{2} \! \mathbb{E}\!\!\left[\!\!\frac{\| \hat{\mathbf{b}}_{\text{QE}} \!-\! \mathbf{b}_{\text{QE}} \|_2^2}{\|\bm{\hbar}(t)\|_2^2}\!\!\right]\!\!,
\end{align}
where $\bm{\Psi}(t) \triangleq \mathbf{w}(t) \odot \mathbf{A}$ and $\bm{\Psi}_a(t) \triangleq \mathrm{blkdiag}( \bm{\Psi}(t), \bm{\Psi}(t)^* )$. Note that the two diagonal blocks of $\bm{\Psi}_a(t)$ are mutually conjugate, this leads to $\lambda_{\min}\!\!\left(\! \bm{\Psi}_a^H\!(t) \bm{\Psi}_a(t) \!\right) = \lambda_{\min}\!\!\left(\! \bm{\Psi}^H\!(t) \bm{\Psi}(t) \!\right)$.
Substituting Eq. (\ref{eq_sQE_orl}) into Eq. (\ref{eq_b_orl}) gives
\begin{align}
    &\| \hat{\mathbf{b}}_{\text{QE}} \!-\! \mathbf{b}_{\text{QE}} \|_2^2 \!\!
        = \!\! \| \bm{\Psi}_{\text{QE}}^\dagger \overline{\mathbf{s}}_h(\mathcal{L}_2) - \mathbf{b}_{\text{QE}} \|_2^2 \nonumber \\
    &= \!\!  \|\! \bm{\Psi}_{\text{QE}}^\dagger (\!\bm{\Psi}_{\text{QE}} \mathbf{b}_{\text{QE}} \!+\! \overline{\mathbf{n}} \!+\! \overline{\mathbf{e}}_p\!)  \!-\! \mathbf{b}_{\text{QE}} \!\|_2^2  \!
        = \! \|\! \bm{\Psi}_{\text{QE}}^\dagger (\overline{\mathbf{n}} \!+\! \overline{\mathbf{e}}_p\!) \!\|_2^2. \label{eq_err}
\end{align}
Based on the trace property $\mathrm{Tr}(\mathbf{x}^H \mathbf{A} \mathbf{x}) = \mathrm{Tr}(\mathbf{A}\mathbf{x} \mathbf{x}^H)$, the expectation of Eq. (\ref{eq_err}) can be derived as
\begin{align}
    \mathbb{E}[ \|\! \bm{\Psi}_{\!\text{QE}}^\dagger \!(\!\overline{\mathbf{n}} \!+\! \overline{\mathbf{e}}_p\!) \!\|_2^2 ] \!\!
        &= \!\! \mathbb{E}\!\left[\! \trace{ (\overline{\mathbf{n}} + \overline{\mathbf{e}}_p)^H (\bm{\Psi}_{\text{QE}}^\dagger)^H \bm{\Psi}_{\text{QE}}^\dagger (\overline{\mathbf{n}} + \overline{\mathbf{e}}_p) } \!\right] \nonumber \\
        &= \!\! \mathbb{E}\!\left[\! \trace{ (\bm{\Psi}_{\text{QE}}^\dagger)^H \bm{\Psi}_{\text{QE}}^\dagger (\overline{\mathbf{n}} + \overline{\mathbf{e}}_p) (\overline{\mathbf{n}} + \overline{\mathbf{e}}_p)^H } \!\right] \nonumber \\
        &= \!\! \trace{\!\! (\!\bm{\Psi}_{\!\text{QE}}^\dagger\!)^H \! \bm{\Psi}_{\!\text{QE}}^\dagger \mathbb{E}\!\left[ \!(\overline{\mathbf{n}} \!+\! \overline{\mathbf{e}}_p) (\overline{\mathbf{n}} \!+\! \overline{\mathbf{e}}_p)^H \!\right] \!\!}\!\!.
\end{align}
According to Lemma \ref{lem_Err_Prony}, the power prediction error converges to zero as the number of antennas increases. Since $\overline{\mathbf{n}}$ and $\overline{\mathbf{e}}_p$ are uncorrelated, the correlation matrix can be expressed as
\begin{align}
    &\lim_{N_t \to \infty} \mathbb{E}\left[ \frac{(\overline{\mathbf{n}} + \overline{\mathbf{e}}_p) (\overline{\mathbf{n}} + \overline{\mathbf{e}}_p)^H}{\|\bm{\hbar}(t)\|_2^2} \right] \nonumber \\
        &= \lim_{N_t \to \infty} \mathbb{E}\left[ \frac{\overline{\mathbf{n}} \overline{\mathbf{n}}^H}{\|\bm{\hbar}(t)\|_2^2} \right]
        = \lim_{N_t \to \infty} \frac{\sigma^2 \bm{\mathcal{S}}_r(\mathcal{L}_2) \bm{\mathcal{S}}_r^H(\mathcal{L}_2)}{N_t \sum_{p=1}^P|\beta_p|^2}.
\end{align}
Therefore, the MSE of $\mathbf{b}_{\text{QE}}$ can be rewritten as
\begin{align}
    &\lim_{N_t \to \infty} \mathbb{E}\left[ \frac{\| \mathbf{b}_{\text{QE}} - \hat{\mathbf{b}}_{\text{QE}} \|_2^2}{\|\bm{\hbar}(t)\|_2^2} \right] 
    = \lim_{N_t \to \infty} \mathbb{E}\left[ \frac{\| \bm{\Psi}_{\text{QE}}^\dagger (\overline{\mathbf{n}} + \overline{\mathbf{e}}_p) \|_2^2}{\|\bm{\hbar}(t)\|_2^2} \right] \nonumber \\
    &= \lim_{N_t \to \infty}  \trace{(\bm{\Psi}_{\text{QE}}^\dagger)^H \bm{\Psi}_{\text{QE}}^\dagger \mathbb{E}\left[ \frac{(\overline{\mathbf{n}} + \overline{\mathbf{e}}_p) (\overline{\mathbf{n}} + \overline{\mathbf{e}}_p)^H}{\|\bm{\hbar}(t)\|_2^2} \right]} \nonumber \\
    &= \frac{\sigma^2}{\| \bm{\hbar}(t) \|_2^2} \trace{(\bm{\Psi}_{\text{QE}}^\dagger)^H \bm{\Psi}_{\text{QE}}^\dagger \bm{\mathcal{S}}_r(\mathcal{L}_2) \bm{\mathcal{S}}_r^H(\mathcal{L}_2)}. \label{eq_MSE_bQE}
\end{align}

For reference wave matrices that simultaneously satisfy Eq. (\ref{eq_CtnQua}) and Eq. (\ref{eq_CtnAmp}), we can verify that
\begin{align}
    \bm{\mathcal{S}}_r^H \cdot \bm{\mathcal{S}}_r \!
        = \!\begin{bmatrix}
                |\bm{\mathcal{S}}_{r,1}|^2 + |\bm{\mathcal{S}}_{r,2}|^2    & \bm{\mathcal{S}}_{r,1}^2 + \bm{\mathcal{S}}_{r,2}^2 \\
                (\bm{\mathcal{S}}_{r,1}^2 + \bm{\mathcal{S}}_{r,2}^2)^*  & |\bm{\mathcal{S}}_{r,1}|^2 + |\bm{\mathcal{S}}_{r,2}|^2
            \end{bmatrix} \!
        = \! \mathbf{I},
\end{align}
which implies that the square matrix $\bm{\mathcal{S}}_r(\mathcal{L}_2)$ is unitary, i.e., $\bm{\mathcal{S}}_r^{-1}(\mathcal{L}_2) \!=\! \bm{\mathcal{S}}_r^H(\mathcal{L}_2)$. By the cyclic property of trace, we obtain
\begin{align}
    &\trace{\!(\bm{\Psi}_{\text{QE}}^\dagger)^H \bm{\Psi}_{\text{QE}}^\dagger \bm{\mathcal{S}}_r(\mathcal{L}_2) \bm{\mathcal{S}}_r^H(\mathcal{L}_2)\!} \!
        = \! \trace{\!\bm{\Psi}_{\text{QE}}^\dagger (\bm{\Psi}_{\text{QE}}^\dagger)^H\!}\!\!. \label{eq_TrPhiQEd}
\end{align}
Considering that
\begin{align}
    \bm{\Psi}_{\text{QE}}^\dagger (\bm{\Psi}_{\text{QE}}^\dagger)^H
        &= (\bm{\Psi}_{\text{QE}}^H \bm{\Psi}_{\text{QE}})^{-1} \bm{\Psi}_{\text{QE}}^H \left( (\bm{\Psi}_{\text{QE}}^H \bm{\Psi}_{\text{QE}})^{-1} \bm{\Psi}_{\text{QE}}^H \right)^H \nonumber \\
        &= \left( (\bm{\Psi}_{\text{QE}}^H \bm{\Psi}_{\text{QE}})^{-1} \right)^H
         = (\bm{\Psi}_{\text{QE}}^H \bm{\Psi}_{\text{QE}})^{-1}.
\end{align}
According to the inequality $\frac{1}{N}\sum_{n=1}^N x_n \geq N/\sum_{n=1}^N \frac{1}{x_n}$, the trace of the above equation is bounded by
\begin{align}
    \trace{\!(\!\bm{\Psi}_{\text{QE}}^H \bm{\Psi}_{\text{QE}}\!)^{-1}\!} \!\!
        &= \!\! \sum_{l} \lambda_l\left( (\bm{\Psi}_{\text{QE}}^H \bm{\Psi}_{\text{QE}})^{-1} \right) \nonumber \\
        &\geq \! \frac{4P^2}{\sum_{l} \frac{1}{\lambda_l\left(\! (\bm{\Psi}_{\text{QE}}^H \! \bm{\Psi}_{\text{QE}})^{-1} \!\right)}}\!
        = \! \frac{4P^2}{\trace{\!\!\bm{\Psi}_{\text{QE}}^H \! \bm{\Psi}_{\text{QE}}\!\!}\!}. \label{eq_TrPhiQEd2}
\end{align}
Based on Eq. (\ref{eq_MSE_bQE}-\ref{eq_TrPhiQEd2}), we can derive
\begin{align}
    \lim_{N_t \to \infty} \mathbb{E}\left[ \frac{\| \mathbf{b}_{\text{QE}} - \hat{\mathbf{b}}_{\text{QE}} \|_2^2}{\|\bm{\hbar}(t)\|_2^2} \right]
        \geq \frac{4 \sigma^2 P^2}{\|\bm{\hbar}(t)\|_2^2 \trace{\bm{\Psi}_{\text{QE}}^H \bm{\Psi}_{\text{QE}}}}.
\end{align}
Thus, 
\begin{align}
    \lim_{N_t \to \infty}\!\! \mathbb{E}\!\!\left[\!\! \frac{\| \! \hat{\bm{\hbar}}_o(t) \!-\! \bm{\hbar}(t) \|_2^2}{\| \bm{\hbar}(t) \! \|_2^2} \!\!\right] \!\!
        \geq \!\! \frac{ 2 \sigma^2\!P^2 }{ \|\!\bm{\hbar}(t)\!\|_2^2 } \!\cdot\! \frac{\lambda_{\min}\!\left( \! \bm{\Psi}^H\!(t) \bm{\Psi}(t) \! \right)}{\trace{\!\bm{\Psi}_{\text{QE}}^H \bm{\Psi}_{\text{QE}}\!}},
\end{align}
which completes the proof of Theorem \ref{thm_LwrBnd}. $\hfill\IEEEQED$

\bibliographystyle{IEEEtran}
\bibliography{ref}
 
\vfill

\end{document}